\documentclass{article} 
\usepackage{iclr2027_conference,times}

\usepackage{amsmath,amsfonts,bm}

\def\eqref#1{equation~\ref{#1}}

\def\1{\bm{1}}

\DeclareMathAlphabet{\mathsfit}{\encodingdefault}{\sfdefault}{m}{sl}
\SetMathAlphabet{\mathsfit}{bold}{\encodingdefault}{\sfdefault}{bx}{n}

\DeclareMathOperator*{\argmax}{arg\,max}

\usepackage{hyperref}
\usepackage{url}
\usepackage[utf8]{inputenc} 
\usepackage[T1]{fontenc}    
\usepackage{hyperref}       
\usepackage{url}            
\usepackage{booktabs}       
\usepackage{amsfonts}       
\usepackage{nicefrac}       
\usepackage{microtype}      
\usepackage{xcolor}         
\usepackage{graphicx} 
\usepackage{amssymb}
\usepackage{amsmath,amsfonts,mathrsfs, amsthm}
\usepackage{mathtools}
\usepackage{url}
\usepackage{seqsplit}
\usepackage{braket}

\usepackage{comment}
\usepackage{subcaption} 
\usepackage[ruled,vlined]{algorithm2e}
\usepackage{enumitem}
\usepackage{multirow}

\newcommand{\bbE}{\mathbb{E}}
\newcommand{\bbR}{\mathbb{R}}

\newcommand{\calG}{\mathcal{G}}

\newcommand{\rmk}{\mathrm{k}}

\newcommand{\rmq}{\mathrm{q}}

\newcommand{\rms}{\mathrm{s}}

\newcommand{\suml}{\sum\limits}

\newcommand{\maxl}{\max\limits}

\newcommand{\tr}{\text{Tr}}
\newcommand{\var}{\text{Var}}

\newcommand{\tth}{\text{th}}

\newcommand{\nwl}{\nonumber\\}

\newtheorem{theorem}{Theorem}

\newtheorem{defi}{Definition}
\newtheorem{assum}{Assumption}

\title{Break the Chain, Gain a Margin:\\ A Theory of Multi-Step Reasoning in LLMs}

\author{Elham Ghanbari, Ashkan Panahi \\
Department of Computer Science and Engineering\\
Chalmers University\\
Gothenburg, Sweden\\
\texttt{\{elhamgh,ashkan.panahi \}@chalmers.se} \\
}

\iclrfinalcopy 
\begin{document}

\maketitle
\fancyhead{}
\renewcommand{\headrulewidth}{0pt}
\begin{abstract}
Despite advances in retrieval-augmented reasoning through reinforcement learning (RL), it remains unclear when and why language models struggle with multi-step reasoning. We study this issue using a graph-based mathematical framework, in which a language model (LM) identifies valid reasoning steps by using statements as nodes and correct links as edges. We present a key theoretical result suggesting that such LMs are capable of internally identifying long reasoning chains. However, without multi-step reasoning, their confidence (margin) in distinguishing true from false links decreases as chains grow longer, making long-range dependencies increasingly error-prone. Motivated by this analysis, we develop theoretical principles for multi-step reasoning that break long chains into shorter segments with larger training margins. We instantiate these principles in PHyRR (Plan-Conditioned Hypergraph Retrieval-Reasoning), a RL framework for question answering (QA). PHyRR first decomposes queries into smaller sub-goals during planning, then performs hypergraph retrieval and reasoning adaptively based on the resulting plan. Its RL rewards further encourage reasoning steps that are theoretically predicted to be more effective. Experiments confirm the predicted margin behavior and show that PHyRR outperforms baselines across four QA benchmarks, with the largest improvements on multi-hop reasoning tasks.
\end{abstract}

\section{Introduction}

To tackle complicated reasoning tasks, modern Large Language Models (LLMs) rely on multiple stages of internal reasoning and information retrieval from external knowledge sources. Among various strategies for this purpose, Reinforcement Learning (RL)-based methods have recently received particular attention as they let a model automatically decide when to retrieve as it reasons. The RL approach is particularly advantageous in multi-step question-answering (QA), where the external evidence needed later is only identifiable once earlier reasoning steps are worked out.

Nevertheless, the mechanisms in multi-step reasoning remain insufficiently understood, and it is still unclear how the chains of reasoning and retrieval simplify difficult tasks that require long internal reasoning chains. 

In this paper, we suggest a theoretical framework to understand and improve chains of reasoning and retrieval. We mathematically describe the basic ability of a language model (LM) to "reason," as the problem of representing an \emph{inference graph} where statements are nodes, and valid support among statements are edges.
Within this theoretical analysis, we show some key results.
First, the inference graph can be represented in a fixed-size space that depends only on its width; long chains do not by themselves require a larger representation. Hence, 
LMs are capable of internally identifying long reasoning chains. Second, the confidence in learning any such representation shrinks steadily as chains grow longer. We describe this confidence in terms of a parameter called representation \emph{margin}. Long chains are representable, but the specific links they depend on sit increasingly close to the decision boundary. In this way, we explain why accuracy degrades with reasoning depth. 

Motivated by this analysis, we further establish a set of theoretical principles for multi-step reasoning, which revolve around the idea of decomposing a long chain into smaller segments that can be learned with higher confidence. Based on these principles, we develop PHyRR, an RL framework for QA. PHyRR employs a novel initial planning component that decomposes a query into a sequence of atomic sub-goals,  after which reasoning and retrieval are performed adaptively based on the plan along a single trajectory. To improve information retrieval, we also introduce a method by constructing a knowledge hypergraph. 
Finally, supported by our theoretical principles, we propose a new multi-component reward during the RL optimization. 

Our contributions are summarized as follows:
\begin{enumerate}[wide, 
labelindent=0pt,itemsep=-2pt]
    \item We present a graph-theoretic analysis of LMs, explaining that long chains of internal reasoning are learned by less confidence, and justifying external chains as a method to cope with this effect.
    \item Based on the theoretical analysis, we 
develop PHyRR framework, including components namely initial planning, an adaptive retrieval-reasoning process including hypergraph retrieval based on plan, and a multi-component RL reward function.  
\item We empirically validate both the theory and the framework. In benchmark experiments, PHyRR consistently shows better accuracy, and ablation studies verify the importance of the theoretically grounded components.
\end{enumerate}

\section{Related Work}
\label{sec:Related Work}

\textbf{Retrieval-Augmented Generation (RAG):}
RAG is one of the most used approaches for increasing the capacity of LLMs with external information \citep{lewis2020rag}. It has evolved from one-shot retrieval to iterative retrieval, and recently to agent-based methods that let models decide how to use retrieval during generation \citep{jin2025searchr1trainingllmsreason, singh2026agentiRAG}. Structured retrieval has also gained attention \citep{GraphRag2026rag}, such as Graph Retrieval-Augmented Generation (GraphRAG), which retrieves from knowledge graphs \citep{ICLR2026_6c9e01d6, guo2025lightrag}, with many variations in architectures and richer information types \citep{luo2025hypergraphrag, luo2025graphr1}.

\textbf{Reasoning in Large Language Models:}
Reasoning is an essential ability in LLMs, and the current research has led to significant improvements. Some early research used chain-of-thought (CoT) prompting \cite{weiCOT}, where models learn to solve a problem by reasoning through generating the thinking sequence before 
the final answer. 
In addition, some recent work moved towards training-based approaches, including OpenAI 
\cite{openai2024openaio1card}, DeepSeek-R1\cite{guo2025deepseekr1}, which illustrate how RL can significantly improve the step-by-step reasoning\cite{chen2025researchlearningreasonsearch}.

\textbf{RL for Retrieval-Augmented Reasoning:}
Recently, researchers have worked to improve the performance of LLMs using RL.
Recent studies have shown that RL algorithms
such as Proximal Policy Optimization (PPO) or Group Relative Policy Optimization (GRPO) \cite{shao2024deepseekmathpushinglimitsmathematical} can improve the retrieval and reasoning capabilities in LLMs \cite{chen2025researchlearningreasonsearch}\cite{guo2025deepseekr1}.
Recently, some RL agents have been developed to model interactions among retrieval and reasoning \cite{guo2025deepseekr1}\cite{jin2025searchr1trainingllmsreason}.
Some frameworks further extend this idea to structured or graph-based settings, such as GraphR1 \cite{luo2025graphr1} and GraphRAG-R1\cite{GraphRAG-R1}, highlighting the potential of RL for GraphRAG-style systems.

\textbf{Theoretical Understanding of Reasoning in LLMs:}
Despite strong empirical performance, the mechanisms of multi-step reasoning in LLMs remain unclear. \citet{wu2026when} analyze how errors propagate and how accuracy changes with chain length, \citet{li2024chain} use circuit complexity to study the reasoning capability of transformers, and other works show that transformers trained with gradient descent learn multi-step reasoning such as path-finding or state-tracking \citep{yang2025multihead, huang2025transformers}.

\section{Theoretical Basis for Reasoning}
\label{sec:theoretical}
In this section, we demonstrate provable benefits of the chain of reasoning by focusing on the basic
ability of language models (LMs) in predicting the relation between two given statements, a property that indicates their capabilities in other downstream tasks, such as text generation. In the following, we give a formal definition of this feature
and discuss its relation to the chain of reasoning. Due to the complexity of the LLMs, we carry out 
our analysis 
in a simplified and idealized scenario.
\subsection{Language Models as Graph Embedding}
\label{sec: LM_Graph}
Consider a directed \emph{inference graph} $\mathcal{G}=(V,E)$ with nodes $V$  and directed edges (arrows) $E$. Each node $v\in V$
corresponds to a possible statement (i.e., a valid string of tokens) in a language, and each edge $(u,v)\in E$, which we simply call a \emph{reason},
shows that the source statement $u$ semantically supports the target $v$, a relation that we also denote by $u\to v$. 
We assume that this relation forms a {\bf partially ordered set (poset)}, i.e., it is reflexive, antisymmetric
and transitive.

 In practice, $\calG$ is large and only fractionally observed. A
 language model (LM) provides a convenient means to
 predict whether a given unseen pair $(u,v)$ belongs to $\calG$, i.e., the relation  $u\to v$ holds true, or not. 
 Here, we consider an ideal scenario, where this goal is achieved by embedding the nodes in a Euclidean space, as defined below:  
\begin{defi}
    For an embedding dimension $m$,
    consider the pair of maps 
    $\mathrm{k}:V\to \mathbb{R}^m$ 
    and 
    $\mathrm{q}: V\to \mathbb{R}^m$, respectively called key and query,
    such that for every edge  $e=(u,v)\in E$ it holds that $\braket{\mathrm{q}(u),\mathrm{k}(v)}> 0$ and for every non-edge $(u,v)\notin E$ it holds that $\braket{\mathrm{q}(u),\mathrm{k}(v)}\leq 0$. 
    Then, we say that $(\mathrm{k}, \mathrm{q})$  is an 
    embedding of $\calG$. 
\end{defi}
However, this definition is ambiguous in multiple ways. For example, one can arbitrarily scale the keys and queries, or introduce proper rotations to them, without affecting their inner product. To avoid such ambiguities, we introduce the following:  

\begin{defi}
    For a finite graph with $n=|V|$ vertices and $N=|E|$ edges, we say that an embedding $(\rmk,\rmq)$ is {\bf canonical} if 
    \begin{eqnarray}\label{eq:canonical}
        \frac 1n\suml_{v\in V}\rmk(v)\rmk^T(v)=I,\quad \frac 1n\suml_{v\in V}\rmq(v)\rmq^T(v)=D, 
    \end{eqnarray}
    where $I$ is the identity matrix and $D$ is a diagonal matrix with non-negative diagonals and $\tr(D)=N$. Moreover, we refer to the smallest value $\epsilon$ of $\braket{\mathrm{q}(u),\mathrm{k}(v)}$ for an edge $e=(u,v)\in E$ as the {\bf margin} and  the corresponding edges as {\bf critical edges}. 
\end{defi}
Canonical embeddings are deeply connected to singular value decomposition (SVD) of weighted adjacency matrices. Their margin $\epsilon$ also reflects the difficulty of embedding a graph by low-rank decomposition. In Appendix \ref{sec: how_well}, we clarify this fact by studying a scenario where edges and non-edges of $\calG$ are independently sampled, and an observed adjacency matrix $\hat A$ is formed by setting observed edges and non-edges to two distinct scalar values, respectively. 
The following informal theorem summarizes the findings in appendix \ref{sec: how_well}.
\begin{theorem}[informal]\label{thm:summary}
    Denote by $\rho:=\frac{N}{n^2}$ the edge density of $\calG$. Suppose that for a fixed number $m$, truncating the adjacency matrix $A$ to the $m$ largest singular values $\{\sigma_i\}$ provides a canonical embedding of $\calG$ with margin $\epsilon$ and we have $\sigma_i\sim \bar\sigma_i\sqrt{N}$ for distinct constants $\bar\sigma_i$.
    Moreover,
    the average number $b$ of sampled edges satisfies $b\sim n$ and refer to $\sigma:=\sqrt{\nicefrac{n}{b}}$ as the effective sampling noise.  Consider the embedding provided by the singular vectors of the $m$ largest singular values of $\hat A$. For this embedding, the asymptotic probability of mistaking each edge purely depends on the true embedding of this edge as well as  $\sigma,\rho$. In particular, for small values of $\sigma$, the probability of missing critical edges is an exclusive function of $\epsilon,\sigma,\rho$.
\end{theorem}
Theorem \ref{thm:summary} identifies three key factors $\epsilon,\rho$ and $\sigma$ in the edge prediction error of the LMs trained by SVD. Concrete expressions are given in corollary \ref{cor:summary} in the appendix. While real-world LMs are different in training, one may expect that these factors play a similar prominent role in them, too. In a numerical experiment (Figure \ref{fig:thm1-flip} in Appendix \ref{sec: how_well}), we evaluate this relationship that confirms the dependency of the probability of missing edges on three key factors.

\subsubsection{When Does an Embedding Exist?}
\label{sec:theory_existence}
In this part, we
shows that the transitivity property of the inference graphs encourages the existence of their low-dimensional embedding. This observation indicates that LMs are capable of internally encoding long reasoning chains. However, we also observe that long chains force the margin $\epsilon$ of the embedding to shrink, which, according to Theorem \ref{thm:summary}, makes the embedding exceedingly more difficult to be correctly learned.  This observation constitutes the core of our justification for the chain of reasoning as a way to combat the shrinkage of the margin and its resulting growth of training error.

To express our result, we remind that the height of a poset is the length of its longest chain (i.e., a total ordering included in it), and its width is the minimum number of disjoint chains entirely covering (partitioning) it. For an inference graph, each covering chain can be interpreted as a \emph{mode of inference}, and hence the width reflects the number of such modes. The height is the longest viable reasoning chain. 
Then, we provide the following result (see appendix \ref{sec:th1_proof} for the proof):
\begin{theorem}\label{thm: existence} 
    Given an inference graph $\calG$ with width $w$ and height $h$:
    \begin{enumerate}
        \item there exists a $2w-$dimensional canonical embedding of $\calG$, 
        and 
        \item the margin $\epsilon$ of every $m-$dimensional canonical embedding of $\calG$ satisfies $\epsilon\leq c\sqrt{\frac mh}$, where $c$ is a universal constant\footnote{For example, $c=4$ works.}. 
    \end{enumerate}
    
\end{theorem}
Theorem \ref{thm: existence} shows that the minimum required dimension of embedding purely depends on the width, and embedding of long chains of arbitrary length $h$ is possible. However, an LM targeting such long chains invariably encodes some critical edges with a margin of $O(1/\sqrt{h})$, which are easy to miss by Theorem \ref{thm:summary}.
(We verify both parts of this theorem numerically shown in  Figures~\ref{fig:therom2-1}--\ref{fig:therom2-2} in Appendix \ref{sec:th1_proof}.)


\subsection{How does the chain of reasoning help?}
 We frame the chain of reasoning as a solution to the challenge presented in section \ref{sec:theory_existence}, namely the difficulty of learning long chains by Euclidean embedding. The idea behind this approach is to restrict the embedding to a sub-poset of $\calG$ with a substantially smaller height and attempt to predict a reason $u\to v$ by finding a path between them within the sub-poset. This is formalized in the following:
\begin{defi}
    For an inference graph $\calG=(V,E)$, we say that a pair $(E_\rms, E_*)$ of subsets of $E$ is an $s-$decomposition if $E_\rms$ is a poset of height less than $s$ and the transitive closure of $E_\rms\cup E_*$ is $E$. In other words, each pair $(u,v)\in E$ is connected by a path in $E_\rms\cup E_*$.
\end{defi}depends purely
 Based on the above, the role of the LM in a chain of reasoning is to embed only the edges in $E_\rms$. The reasons in $E_*$ are manually imposed. This may include various operations. For example, $(u,v)\in E_*$ may mean that $v$ is obtained by appending to $u$ particular prompts or external information retrieved by querying $u$. Note that the existence of $E_*$ is essential, as it breaks the long chains into smaller pieces covered by $E_\rms$. This observation suggests that {\bf prompt engineering, information retrieval, and other hand-crafted actions play a critical role in the success of the chain of reasoning}.

\section{PHyRR Framework}
\label{sec:framework}
Our theory in Section \ref{sec:theoretical} suggests two sets of basic principles for a suitable chain of reasoning. These principles are the basis of the PHyRR framework 
and are detailed below:
\begin{description}[style=unboxed, leftmargin=0cm]
    \item [Ease of Training:] The main goal of the decomposition $(E_\rms, E_*)$ is to make sure that training an embedding for $E_\rms$ (fine-tuning by RL) is easier than the entire graph. Theorem \ref{thm:summary} suggests controlling three factors to achieve this:
    \begin{enumerate}
        \item The effective noise $\sigma$ should be reduced. 
        \item The edge density $\rho$ should be reduced by selecting fewer edges in $E_\rms$. 
        \item The margin $\epsilon$ is increased. 
    \end{enumerate}
    \item [Ease of implementation:] The strategy of decomposing the graph into $(E_\rms, E_*)$ poses a natural difficulty during inference, one needs to identify a connecting chain in $E_\rms\cup E_*$ between two given nodes. This problem is resolved by making sure that such a chain is unique. In other words, one ideally requires that every node in $E_\rms\cup E_*$ has at most one direct predecessor and hence $E_\rms\cup E_*$ consists of parallel paths that we refer to as \emph{trajectories}. In this case, an LLM can implement not only the edges in $E_s$ but an entire trajectory by invoking edges in $E_*$, as external actions through generating special tokens.
\end{description}

PHyRR realizes these principles through three key components. The \textit{planning component} (section \ref{sec:planer}) addresses ease of training by defining short, atomic sub-goals before reasoning begins.
In this component, a plan is generated once, at the start of the trajectory, and then held fixed as an anchor for the retrieval and reasoning that follow. In this way, it keeps $E_s$ small at each step and 
also increases the margin $\epsilon$ by inducing shorter segments. The planning component also addresses ease of implementation by shifting the entire reasoning chain to a region of the underlying inference graph with reduced uncertainty, hence unique chains. 

After 
planning, PHyRR applies an \textit{iterative and adaptive retrieval-reasoning process} (Section \ref{sec:ret-reas}), solely conducted by an LLM. The underlying retrieval mechanism (Section \ref{sec:Hypergraph Retrieval}) provides a key part of the externally imposed edges $E_*$: each retrieved fact becomes a connecting edge in it. This process addresses ease of implementation too: at each step, the RL-trained policy (i.e., the LLM) automatically decides either to generate a query and actuate external retrieval ($E_*$), or to undergo internal reasoning ($E_s$). 
This mixed process of retrieval and reasoning is what RL optimizes (Section \ref{se:grpo}). The third component of PHyRR is accordingly a \textit{multi-component reward} (Section \ref{sec:alg_reward}) toward low noise, low density, and high margin as described above.
We describe these component.

\begin{figure}[t]
  \centering
  \includegraphics[width=0.82\textwidth]{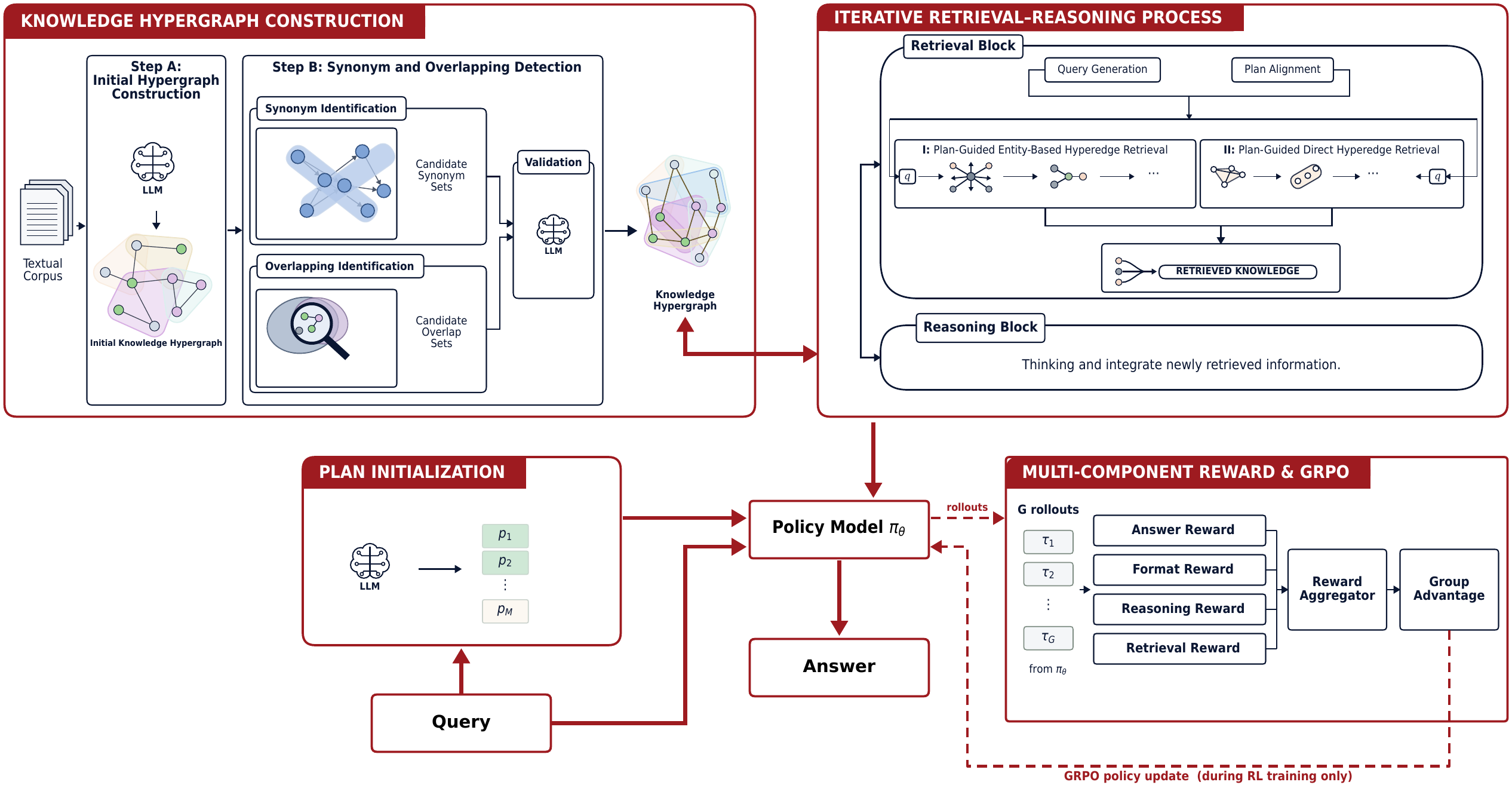}
  \caption{Overview of PHyRR.}
  \label{fig:framework}
\end{figure}

\subsection{Planning}
\label{sec:planer}
The planning component in PHyRR breaks each query into a small number of  
short sub-goals. Then, the model is not required to discover such a decomposition itself during the reasoning process, which reduces the probability of a wrong chain of reasoning and directly enhances the model's confidence at each step.
This component also addresses a practical problem in multi-hop QA, known as the cold-start effect, where a model starts a limited exploration without a full overview of the question. As such, planning decreases initial uncertainty by avoiding guessing a possible reasoning trajectory.
We describe the planning component as a randomized map $\mathrm{plan}_\mathrm{I}(q) = \{ p_1, p_2, \ldots, p_M \} \sim P^{(0)}(\cdot \mid q) $ of the query $q$. This map is implemented by an LLM and 
a prompt $\mathcal{P}_{\mathrm{plan}}$ (Appendix \ref{propmt}), instructing it to analyze the question and break it down into small parts, together with a high-level roadmap. All sub-goals 
are constructed to be semantically atomic, i.e., focusing on only one reasoning intention, non-redundant, and sufficiently abstract.
This plan acts as a constant anchor for the entire trajectory, including every reasoning and retrieval step, assisting them in deciding the next step better.

\subsection{Iterative Retrieval--Reasoning through Plan}
\label{sec:ret-reas}
Now, we focus on the chain of reasoning and retrieval, which we define as a sequence $\tau:=\left\{y_t\right\}$ of \emph{links} $y_t$. Each link $y_t=(\lambda_t,s_t)$ at an iteration $t=0,1,\ldots$  consists of a generated string $s_t$   and an index $\lambda_t\in\{\texttt{plan, think, retrieve, answer}\}$ describing how it is generated. A trajectory is a realization of $\tau$. Further, we denote by $\tau_t$ the trajectory generated up to (not including) time $t$. In particular, $\tau_0=\{\}$.  
As explained in Section \ref{sec:planer}, PHyRR initializes a trajectory by generating a plan $\mathrm{plan_{I}}$. 
The trajectory is terminated after the index \texttt{answer} is invoked. Accordingly, at the termination time $T$, we set $\lambda_T=\texttt{answer}$ and use $s_T$ as the final answer. 
In the middle of the trajectory, i.e., $t=1,2,\ldots,T-1$, the indices $\texttt{think, retrieve}$ are utilized. 
Given a query $q$, the generated plan $\mathrm{plan_{I}}$, and an external knowledge source $\mathcal{GH}$, the trajectory $\tau$ is sequentially generated by the LLM with trainable weights $\theta$, under the prompt $\mathcal{P}_{\mathrm{AgenticQA}}$ (Figure \ref{promt_proposed}, Appendix \ref{propmt}). We denote this procedure by $P_{\theta}(\tau \mid q, \mathrm{plan_{I}};\ \mathcal{GH})$, emphasizing its dependence on the plan, the LLM weights $\theta$, and the knowledge hypergraph  \( \mathcal{GH} \) for retrieval. Here, \( \mathcal{GH} \) is a structured knowledge source built over the external corpus, whose construction and use in retrieval we describe in Section \ref{sec:Hypergraph Retrieval}.
The sequential nature of the trajectory is written as:
{\small
\begin{equation} P_{\theta}\!\left(\tau \mid q;\mathrm{plan}_{I},\mathcal{GH}\right) = \prod\nolimits_{t=1}^{T} \pi_{\theta}\!\left(y_t \mid \tau_t;\mathcal{GH}\right), \label{eq:finalreret} \end{equation}}
where $\pi_{\theta}(y_t \mid \tau_t;\mathcal{GH})$ describes how an individual link $y_t$ is generated from the previous links in $\tau_t$. A key aspect of the relation in \eqref{eq:finalreret} is that it allows the reasoning steps with $\lambda_t=\texttt{think}$ to actively invoke and control retrieval steps with $\lambda_t=\texttt{retrieve}$, while the retrieved information reshapes subsequent reasoning steps with $\lambda_t=\texttt{think}$ or $\lambda_t=\texttt{answer}$. This reflects the core aspect of PHyRR, namely
the progressive exploration of the structured knowledge 
in a dynamic and plan-aware 
that supports multi-hop reasoning. 
Depending on the index $\lambda_t$ of each link $y_t$, the description of the policy $\pi_\theta$ is different and corresponds to one of the two above mechanisms. 
During the reasoning steps with $\lambda_t=\texttt{think}$ or $\lambda_t=\texttt{answer}$, the LLM further generates $s_t$ as a string following $(\tau_t,\lambda_t)$. However, for the retrieval steps with $\lambda_t=\texttt{retrieve}$, the LLM is interrupted and $s_t=c_t$ is generated by equation \ref{eq:relret} where $r_{<t}$ is the collection of all reasoning links before $t$, i.e., all $y_{t'}$ at $t'<t$ with $\lambda_{t'}=\texttt{think}$. We describe this stage in Section \ref{sec:Hypergraph Retrieval}.
\begin{equation}
c_t \sim P_{\mathrm{ret}}\!\left(c_t \mid r_{<t},\ q;\  \mathrm{plan_{I}}, \mathcal{GH}\right).
\label{eq:relret}
\end{equation}

\subsubsection{Hypergraph Retrieval based on Plan}
\label{sec:Hypergraph Retrieval}
As previously mentioned, the retrieval mechanism targets the key component of breaking long reasoning chains with externally imposed edges ($E^*$). In this way, it reduces the internal chain of reasoning required by LLMs and increases their margin. This is what makes retrieval essential to the PHyRR framework.
In PHyRR, we retrieve information from a knowledge hypergraph rather than text or a graph, because a hypergraph can support higher-order relationships. This allows a single retrieval step to replace multiple steps based on distinct queries and reduce the chain even further.
We build a knowledge hypergraph 
$\mathcal{GH}=(V,E)$, where $V=\left\{v_1,\ v_2,\ \ldots,v_n\right\}$ is a set of nodes representing entities or concepts, and $E=\left\{e_1,e_2\,\ \ldots,e_m\right\}$ is the set of hyperedges representing higher-order relations. In particular, each hyperedge $e_j\in E$ is described by  $e_j=\left(s_j,\ell_j\right)$,  where\ $s_j=\left\{v_{j,1},\ v_{j,2},\ \ldots,v_{j,l_j}\right\}\ \subseteq V\ $ is a non-empty subset of participating nodes, $\ell_j$ is the natural language description of the relation $e_j$ represents. With an abuse of notation, we refer to the first component (node subset) of a hyperedge $e$ by  $s_e$. For a given corpus $\mathcal{K}$, we construct $\mathcal{GH}$ using an LLM
(Appendix \ref{sec:alg_hyper}). To reduce ambiguity from synonymous or overlapping facts, we merge semantically equivalent entities and redundant relations (details in Appendix \ref{sec:alg_hyper}).

Then, to improve multi-step reasoning, we retrieve from the knowledge hypergraph  $\mathcal{GH}$ within the reasoning chain, conditioning on both the reasoning so far and the plan.
We explain this procedure below. 
In this part, we frequently refer to a given, but arbitrary similarity function $\mathrm{sim}(\ldotp,\ldotp)$ between real-valued vectors.
In retrieval states with $\lambda_t=\texttt{retrieve}$,
the system 
requests retrieval by generating 
a new query $q_t$ 
based on the reasoning states $r_{< t}$, the plan and the input query $q$: 
\begin{equation}
q_t \sim P_{\text{query}}\!\left(q_t \mid r_{< t},\, q; \mathrm{plan}_{\mathrm{I}}\right).
\label{eq:queyt}
\end{equation}
Then, we use the query $q_t$ to retrieve  the response $c_t$ from the hypergraph $\mathcal{GH}$: 
\begin{equation}
c_t \sim P_{\mathrm{extract}}\!\left(c \mid q_t
; 
\mathrm{plan_{I}},
\mathcal{GH}\right).
\label{eq:retgq}
\end{equation}
Note that the distribution $P_{\mathrm{ret}}$ in \eqref{eq:relret} coincides with the marginalization of the product $P_{\mathrm{extract}}P_{\mathrm{query}}$, given in \eqref{eq:queyt} and \eqref{eq:retgq}, on the locally generated query $q_t$. 
The retrieved knowledge \( c_t \) provides relevant entities and hyperedges to the current state of reasoning, and is incorporated in generating the next reasoning states. While existing methods rely on entity expansion and hyperedge matching \citep{luo2025hypergraphrag, luo2025graphr1}, we extend this process by incorporating planning 
to guide retrieval.
Specifically, we adapt both components to 
the plan $\mathrm{plan_{I}}$ in addition to the query $q_t$. This transforms retrieval from a static similarity search into a dynamic process based on a plan. So, we first select the most relevant sub-plan $p^*$ 
to $q_t$ based on $p^* = \argmax_{i \in \{p_1,\ldots,p_M\}} \; \mathrm{sim}\bigl(\phi(q_t), \phi(p_i)\bigr)$.
Next, the query undergoes two parallel process paths, which are then fused:

\textit{(I) Plan-Guided Entity-Based Hyperedge Retrieval:}
We first identify a set of top-ranked entities $\mathrm{Ret^V}(q_t)$ from $V$ based on their similarity to $V_{q_t}$, weighted with the selected sub-plan $p^*$:
\begin{equation}
\mathrm{Ret^V}(q_t)
=
\argmax^k_{v \in V}
\Bigl(
\mathrm{sim}\bigl(\phi(V_{q_t}), \phi(v)\bigr)
\cdot
\psi_V(v, p^*)
\Bigr),
\label{eq:path1}
\end{equation}
where $ \phi(V_{q_t})$
 is the aggregated embedding of the entities extracted from $q_t$, and $\psi_V(v, p^*)$ is a softmax normalized similarity between $v$ and 
 $p^*$ that promotes selecting entities well aligned with the plan.
We use $\mathrm{Ret^V}(q_t)$ to  collect a sorted list $\mathrm{Fact^V}_{q_t}$ of related hyperedges to $q_t$:
\begin{equation}
\mathrm{Fact}^V_{q_t}
=
\bigcup_{v_i \in \mathrm{Ret^{V}}(q_t)}
\left\{
e \in E
\;\middle|\;
v_i \in s_{e},\; 
\right\},
\label{eq:ret1}
\end{equation}
\textit{(II) Plan-Guided Direct Hyperedge Retrieval:}
We directly retrieves a sorted list $\mathrm{Fact^E}(q_t)
$ of hyperedges based on their similarity to the query  $q_t$ and the current sub-plan $p^*$ in equation \ref{eq:path2}, where $\psi_H(e, p^*)$ is another softmax normalized weight 
between the hyperedge and the current sub-plan. 
\begin{equation}
\mathrm{Fact^E}(q_t)
=
\argmax^k_{e \in E}
\Bigl(
\mathrm{sim}\bigl(\phi(q_t), \phi(e)\bigr)
\cdot
\psi_H(e, p^*)
\Bigr),
\label{eq:path2}
\end{equation}
To produce the retrieved knowledge $c_t$, 
that are most relevant to the reasoning and the plan, we use a reciprocal rank $\mathrm{Score}(f \mid p^*)
=
\sum_{j \in \{\mathrm{V, E}\}}
\frac{1}{\operatorname{rank}_j(f)}$,  
to combine $\operatorname{rank_V}(f)$ and $\operatorname{rank_E}(f)$ which denote the rank of the fact $f$ 
in the plan-based retrieval lists $\mathrm{Fact}^{V}_{q_t}$ and $\mathrm{Fact}^{E}_{q_t}$, respectively.

\subsection{Policy Optimization via GRPO}
\label{se:grpo}
Finally, we explain training PHyRR, which is done by tuning the weights $\theta$ of the LLM. For this reason, we define a trajectory-level reward function $R(\tau)$, reflecting the overall quality of a trajectory including the correctness of the final answer $s_T$, the coherence and usefulness of intermediate reasoning steps, and the relevance and effectiveness of the retrieved information.  We describe this reward function in Section \ref{sec:alg_reward}. Training entails maximizing the expected reward of the 
trajectory:
\begin{eqnarray}
\max_{\theta}
\;\mathbb{E}_{\tau \sim P_\theta(\tau\mid q; \mathrm{plan_{I}, \mathcal{GH})}}
\big[ R(\tau) \big]- \beta\, \mathcal{D}_{\mathrm{KL}}[\pi_\theta \,\|\, \pi_{\mathrm{ref}}],
\label{opt}
\end{eqnarray}where the expectation is also taken over $q\sim \mathcal{D},\  \mathrm{plan_{I}}\sim P^{(0)}(\mathrm{plan_{I}} \mid q)$ with $\mathcal{D}$ denoting the query distribution. The term $-\beta\, \mathcal{D}_{\mathrm{KL}}[\pi_\theta \,\|\, \pi_{\mathrm{ref}}]$ is a common regularization based on the Kullback–Leibler divergence $\mathcal{D}_{\mathrm{KL}}$ of the distributions generated by the trained LLM and a reference LLM. To solve the problem in \eqref{opt}, 
we use Group Relative Policy Optimization (GRPO) \cite{shao2024deepseekmathpushinglimitsmathematical} by framing \eqref{opt} as an RL problem with $\pi_\theta$ in \eqref{eq:finalreret} as the policy and $\tau_t$ as the states.

\subsubsection{Multi-Component Reward Design}
\label{sec:alg_reward}
We introduce a multi-component reward function $R(\tau)$ to evaluate retrieval and reasoning throughout a trajectory $\tau$ in \eqref{eq:total_reward}, where $(\omega_i)_i$ denotes the weights of the sub-rewards.
\begin{equation}
R(\tau)=
    \omega_1 R_{\text{Answer}}(\tau)
        + \omega_2 R_{\text{Format}}(\tau)
    + \omega_3 R_{\text{Reasoning}}(\tau)\\
    + \omega_4 R_{\text{Retrieval}}(\tau)
\label{eq:total_reward}
\end{equation}
\textbf{Answer Reward:}
We define the answer reward $R_{\text{Answer}}$ as the F1 score between the predicted answer $a$ generated in $\tau$ and the gold answer $a_*$, which is widely used for evaluating the predicted answer.

\textbf{Format Reward:}
We introduce the format reward $R_{\text{Format}}$ to enforce a structural output format as:
{\small
\begin{eqnarray}
R_{\text{Format}}(\tau)
= \frac{1}{3}
\left(
\frac{1}{T}\sum_{t=1}^{T} I^{\mathrm{T}}_t
+ \frac{1}{\max(1,T_\mathrm{R})}\sum_{t=1}^{T} I^\mathrm{R}_t
+ I^\mathrm{A}_t
\right),
\label{format}
\end{eqnarray}}where 
$T_\mathrm{R}$ is the number of retrieval steps. Here, $I^\mathrm{T}_t$, $I^\mathrm{R}_t$, and $I^\mathrm{A}_t$ are indicator functions that respectively check whether step $t$ has a well-formed \texttt{<think>...</think>} tags, a valid \texttt{{<query>..</query>}} and \texttt{<Information>...</Information>} pairs, and exactly one well-formed \texttt{<answer>...</answer>}, returning 1 if true and 0 otherwise.

\textbf{Reasoning and Retrieval Rewards:}
We introduce the reasoning and retrieval rewards in Eqs.\ref{eq:resean} and \ref{eq:ret}, respectively. If $R_{Answer}=1$, we set the 
these rewards to 1; otherwise, we use their computed values. 
Let 
reasoning trajectory be
$\tau_{\text{think}} = \{ r_1, \ldots, r_{T}\}$ consisting of all links $y_t$ with $\lambda_t=\texttt{think}$, \(K_t\) denotes the retrieved knowledge at step \(t\), \(K_R = \bigcup_t K_t\) the total retrieved knowledge, \(Q_t\) the query at step \(t\), \(P\) the reasoning plan and \(V(\cdot)\) the set of entities extracted from a text block.
{\small
\begin{equation}
\begin{aligned}
R_{\text{Reasoning}}
=\gamma.\Bigg(I_{sgn}\!\left[\,|\tau_{\mathrm{think}}| \in [S_{\min}, S_{\max}]\,\right] + I[\mathcal{L} \cap \tau_{\text{think}} \neq \emptyset]
- I\left[\frac{
\left| \mathcal{V}(\tau_{\text{think}}) \setminus \mathcal{V}\!\left( {K}_{R} \right) \right|
}{
\left| \mathcal{V}(\tau_{\text{think}}) \right|}>0.5\right]\Bigg)
\label{eq:resean}
\end{aligned}
\end{equation}
\begin{equation}
\begin{aligned}
R_{\mathrm{Retrieval}}
= \gamma. \Bigg( I_{sgn}[a_* \cap {K}_{R} \neq \emptyset]
+ I\left[\left( \frac{1}{T_{R}} \sum_{t=1}^{T_{R}} 
    \frac{ \left| {Q}_{t} \cap 
    \left( {P} \cup {K}_{t-1} \right) 
  \right| }
         {|{Q}_{t}|) }\right)>0.5\right]
 \Bigg)
\end{aligned}
\label{eq:ret}
\end{equation}}where $I_{sgn}[.]$ is a bipolar indicator that gives +1 if true and -1 otherwise, $I[.]$ is the standard indicator returning 1 if true and 0 otherwise, and $\gamma$ is a scaling hyperparameter. In reasoning reward, $ I[\mathcal{L} \cap \tau_{\text{think}} \neq \emptyset]$ shows the reasoning trajectory contains at least one keyword from the predefined logical/verification vocabulary set $\mathcal{L}$. The last term is a hallucination penalty that 
prevents the generation of unsupported facts 
that do not exist in the retrieved knowledge.
In the retrieval reward, the first term checks whether the gold answer overlaps with the retrieved knowledge or not.
The second term checks if each query follows the plan and previously retrieved information by measuring how well it connects to them.

\section{Experimental Evaluation}
\label{sec:experiment}
This section 
presents 
evaluation of PHyRR through three research questions:
(RQ1) Does it outperform QA baselines? (RQ2) How do its components contribute to performance? (RQ3) Does plan improve early-stage performance and reduce cold-start issues?
\begin{figure}[t]
  \centering
  \begin{subfigure}[b]{0.4\textwidth}
    \centering
    \includegraphics[width=\linewidth]{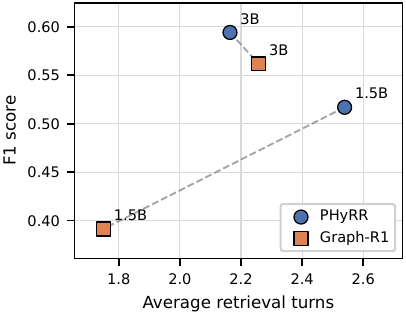}
    \caption{HotpotQA}
    \label{fig:hotturn}
  \end{subfigure}
  \hfill
  \begin{subfigure}[b]{0.4\textwidth}
    \centering
    \includegraphics[width=\linewidth]{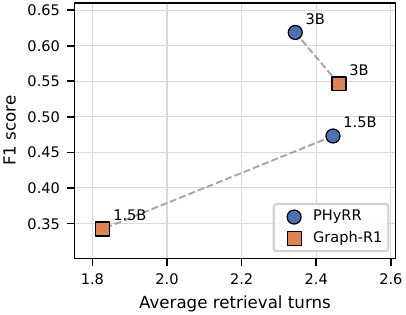}
    \caption{2Wiki}
    \label{fig:wikiturn}
  \end{subfigure}
  \caption{PHyRR vs.\ Graph-R1 on Qwen2.5-3B and 1.5B in terms of retrieval turns.}
  \label{fig:turnf1}
\end{figure}

\begin{table}[t]
  \caption{The results of different methods on QA benchmarks. 
  \textit{"--"} mean no knowledge interaction while \textit{Text}, and \textit{Graph} represent text-based and graph-based knowledge, respectively. 
  }
  \centering
  \small
  \resizebox{\textwidth}{!}{%
    \begin{tabular}{l c c cc cc cc cc cc}
      \toprule
      \textbf{Method} & \multicolumn{2}{c}{\textbf{Category}} & \multicolumn{4}{c}{\textbf{Multi-Hop QA}} & \multicolumn{4}{c}{\textbf{Single-Hop QA}} & \multicolumn{2}{c}{\textbf{AVG}} \\
      \cmidrule(lr){2-3} \cmidrule(lr){4-7} \cmidrule(lr){8-11} \cmidrule(lr){12-13}
      & Prompt/RL & Knowledge & \multicolumn{2}{c}{\textbf{HotpotQA}} & \multicolumn{2}{c}{\textbf{2Wiki}} & \multicolumn{2}{c}{\textbf{PopQA}} & \multicolumn{2}{c}{\textbf{TriviaQA}} & \multicolumn{2}{c}{\textbf{Overall}} \\
      \cmidrule(lr){4-5} \cmidrule(lr){6-7} \cmidrule(lr){8-9} \cmidrule(lr){10-11} \cmidrule(lr){12-13}
      & & & EM & F1 & EM & F1 & EM & F1 & EM & F1 & EM & F1 \\
      \midrule
      
      \multicolumn{13}{c}{\textbf{Qwen2.5-3B-Instruct}} \\
      \midrule
      IO (LLM-only)   
      & Prompt  & -     
      & 4.68  & 10.82 
      & 0.78  & 8.52  
      & 2.34  & 10.47 
      & 3.12  & 13.08 
      & 2.73  & 10.72 \\
      StandardRAG     & Prompt  & Text  
      & 6.37  & 15.33 
      & 1.82  & 12.49 
      & 4.68  & 14.69 
      & 7.03  & 24.04 
      & 4.98  & 16.64 \\
      HyperGraphRAG   & Prompt  & Graph 
      & 7.03  & 18.19 
      & 3.51  & 15.18 
      & 7.81  & 16.73 
      & 9.63  & 26.82 
      & 7.00  & 19.23 \\
      R1              & RL & -     
      & 17.10 & 26.27 
      & 19.81 & 24.94 
      & 14.32 & 27.62 
      & 39.34 & 47.50 
      & 22.64 & 31.58 \\
      Search-R1       & RL & Text  
      & 30.10 & 45.86 
      & 28.54 & 40.46 
      & 29.10 & 36.83 
      & 42.50 & 49.72 
      & 32.56 & 43.22 \\
      Graph-R1        & RL & Graph 
      & 49.06 & 56.17 
      & 48.96 & 54.63 
      & 37.50 & 45.14 
      & 53.91 & 62.06 
      & 47.36 & 54.50 \\
      \textbf{PHyRR} & RL & Graph & \textbf{52.34}
      & \textbf{59.41}
      & \textbf{57.03}
      & \textbf{61.86}
      &  \textbf{42.97}
      &  \textbf{47.94}
      & \textbf{56.59}
      & \textbf{65.85}
      & 
      \textbf{52.23} & \textbf{58.77} \\
      
      \midrule
      \multicolumn{13}{c}{\textbf{Qwen2.5-1.5B-Instruct}} \\
      \midrule
      IO (LLM-only)   & Prompt  & -     
      & 3.12  & 6.49  
      & 0.56  & 7.42  
      & 1.56  & 7.27 
      & 3.12  & 6.82  
      & 2.09  & 7.00 \\
      StandardRAG     & Prompt  & Text  
      & 3.90  & 8.54  
      & 1.56  & 11.32  
      & 4.03  & 12.73  
      & 7.81  & 16.8  
      & 4.33  & 12.35 \\
      HyperGraphRAG   & Prompt  & Graph 
      & 4.17  & 10.09  
      & 7.81  & 13.78  
      & 3.61  & 11.67  
      & 7.04  & 15.41  
      & 5.66  & 12.74 \\
      R1              & RL & -     
      & 13.49  & 20.11 
      & 17.15  & 26.73  
      & 18.86  & 20.67  
      & 21.45  & 35.04  
      & 17.74  & 25.64 \\
      Search-R1       & RL & Text 
      & 31.25  & 38.49  
      & 18.03  & 29.4  
      & 31.09  & 39.19  
      & 33.75  & 45.27  
      & 28.53  & 38.09 \\
      Graph-R1        & RL & Graph 
      & 35.16 & 39.14 
      & 28.90 & 34.23 
      & 35.93 & 42.67 
      & 46.09 & 55.65 
      & 36.52 & 42.92 \\
      \textbf{PHyRR} & RL & Graph 
      & \textbf{45.31}
      & \textbf{51.69}
      & \textbf{41.41}
      & \textbf{47.30}
      & \textbf{40.62}
      & \textbf{45.94}
      &  \textbf{53.91}
      & \textbf{62.88}
      & \textbf{45.31} & \textbf{51.95} \\
      \bottomrule
    \end{tabular}%
  }
  \label{tab:qwen_results}
\end{table}

\subsection{Performance Results (RQ1)}
\begin{figure*}[t]
  \centering
  \begin{subfigure}[t]{0.47\textwidth}
    \centering
    \includegraphics[width=\linewidth]{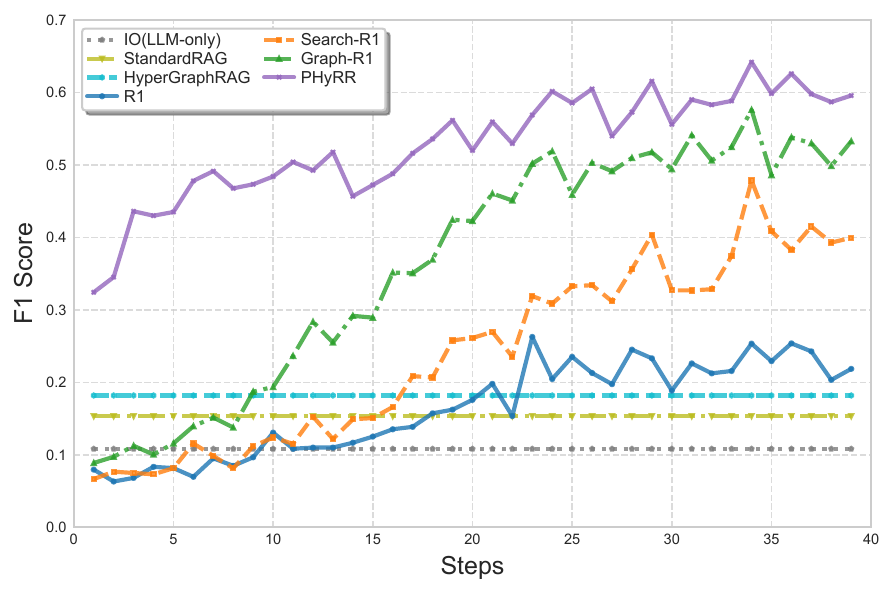}
    \caption{HotpotQA Dataset}
    \label{fig:f1_a}
  \end{subfigure}
  \begin{subfigure}[t]{0.47\textwidth}
    \centering
    \includegraphics[width=\linewidth]{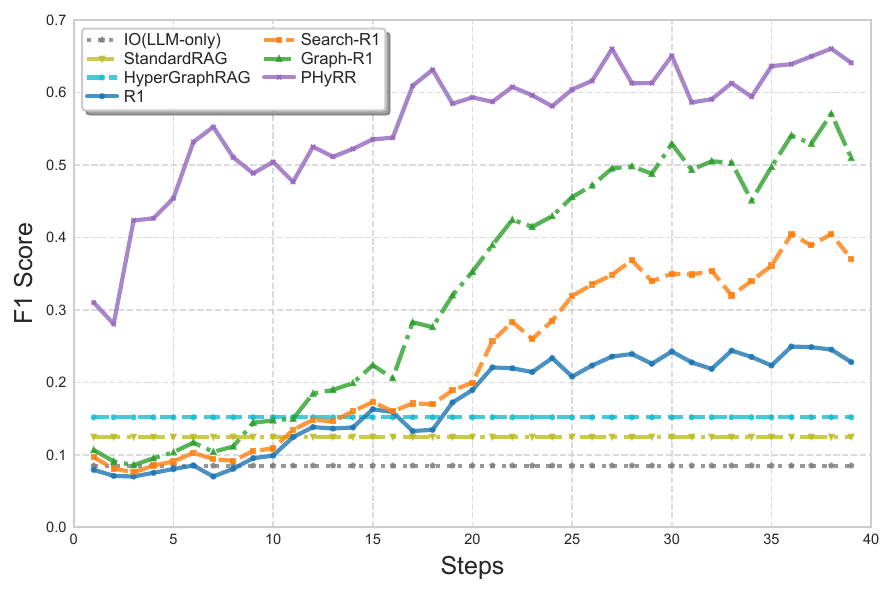}
    \caption{2Wiki Dataset}
    \label{fig:f1_b}
  \end{subfigure}
  \caption{Step-wise F1 score on multi-hop datasets based on Qwen2.5-3B.}
  \label{fig:main2dataset}
\end{figure*}

We compared the performance of
PHyRR with baselines shown in Table \ref{tab:qwen_results}.   
Based on these results 
PHyRR achieves the best performance. We can highlight the following findings: First, prompt-engineered models struggle most with multi-hop reasoning, while RL-based methods improve markedly. Second, results show that methods using structured knowledge for retrieval generally outperform text-based retrieval, confirming the value of higher-order relationships; PHyRR improves further still, showing structure alone is not enough. Third, RL-based methods without an effective approach fail to achieve high results, while PHyRR, which combines RL with structured interaction among planning, retrieval, and reasoning and uses a multi-component reward, is consistently better. 
We also compare PHyRR with the best baseline, GraphR1, in Figure \ref{fig:turnf1} in terms of retrieval turns to see whether its accuracy gains come from retrieving more efficiently or not.
On the Qwen2.5-3B, PHyRR achieves a higher F1 with fewer retrieval turns on both datasets, indicating more efficient retrieval. On the Qwen2.5-1.5B, PHyRR uses more retrieval turns, suggesting that the smaller model relies on more additional retrieval to compensate for its weaknesses. We also examine how the models improve step-by-step in Figure \ref{fig:main2dataset} 
. We find that PHyRR gains performance much faster in the early stages, confirming that it effectively avoids the cold-start problem (Section \ref{sec:cold}). 
\subsection{ Ablation Studies (RQ2)}
Planning and the multi-component reward are motivated by ease of training (Section \ref{sec:framework}). Here, we test how critical these two components are in the PHyRR design.
We start from the full model 
and incrementally disable planning and the components of the reward, 
as shown in Table \ref{tab:ablation}. Removing the plan decreases the performance, particularly on multi-hop tasks, exactly where longer chains make the margin problem worse. 
Replacing the multi-component reward with simple outcome and format rewards shows that performance drops as well.
This result confirms that planning and the multi-reward are necessary, not just theoretically motivated.
Although the impact of these components is visible across all models, it is especially strong for Qwen2.5-1.5B, suggesting that models with less capacity depend more on both components. For example, on 2Wiki, removing both planning and the multi-component reward lowers the EM of Qwen2.5-1.5B from 41.41 to 28.90, compared with a drop from 57.03 to 49.09  for Qwen2.5-3B.

\begin{table}[t]
\centering
\caption{Ablation study of PHyRR. PL = Plan, MR = Multi-reward, HG = Hypergraph. Values in parentheses show the average gain over the HG-only row.}
\label{tab:ablation}
\resizebox{\textwidth}{!}{%
\begin{tabular}{l l cc cc cc cc cc}
\toprule
\textbf{Method} & \textbf{Components} & \multicolumn{2}{c}{\textbf{HotpotQA}} & \multicolumn{2}{c}{\textbf{2Wiki}} & \multicolumn{2}{c}{\textbf{PopQA}} & \multicolumn{2}{c}{\textbf{TriviaQA}} & \multicolumn{2}{c}{\textbf{Avg}} \\
\cmidrule(lr){3-4} \cmidrule(lr){5-6} \cmidrule(lr){7-8} \cmidrule(lr){9-10} \cmidrule(lr){11-12}
& & EM & F1 & EM & F1 & EM & F1 & EM & F1 & EM ($\Delta$) & F1 ($\Delta$) \\
\midrule
\multicolumn{12}{c}{\textit{Qwen2.5-3B-Instruct}} \\
\midrule
w/o PL, w/o MR & (HG)       & 49.59 & 56.31 & 49.09 & 56.72 & 37.50 & 44.85 & 53.47 & 64.22 & 47.41\small{(--)}    & 55.53\small{(--)} \\
w/o MR         & (PL+HG)    & 50.78 & 57.33 & 51.56 & 58.08 & 41.40 & 45.85 & 54.68 & 64.17 & 49.61\small{(+2.20)} & 56.36\small{(+0.83)} \\
w/o PL         & (MR+HG)    & 51.62 & 58.84 & 53.90 & 60.72 & 42.18 & 47.61 & 54.69 & 64.21 & 50.60\small{(+3.19)} & 57.85\small{(+2.32)} \\
PHyRR (Full)   & (PL+MR+HG) & \textbf{52.34} & \textbf{59.41} & \textbf{57.03} & \textbf{61.86} & \textbf{42.97} & \textbf{47.94} & \textbf{56.59} & \textbf{65.85} & \textbf{52.23}\small{(+4.82)} & \textbf{58.77}\small{(+3.24)} \\
\midrule
\multicolumn{12}{c}{\textit{Qwen2.5-1.5B-Instruct}} \\
\midrule
w/o PL, w/o MR & (HG)       & 41.41 & 47.99 & 28.90 & 36.44 & 36.72 & 44.17 & 50.01 & 56.67 & 39.26\small{(--)}    & 46.32\small{(--)} \\
w/o MR         & (PL+HG)    & 41.41 & 48.41 & 36.72 & 45.74 & 37.50 & 44.75 & 50.78 & 59.95 & 41.60\small{(+2.34)} & 49.71\small{(+3.39)} \\
w/o PL         & (MR+HG)    & 42.18 & 49.54 & 38.27 & 46.83 & 38.28 & 44.51 & 51.47 & 60.47 & 42.55\small{(+3.29)} & 50.34\small{(+4.02)} \\
PHyRR (Full)   & (PL+MR+HG) & \textbf{45.31} & \textbf{51.69} & \textbf{41.41} & \textbf{47.30} & \textbf{40.62} & \textbf{45.94} & \textbf{53.91} & \textbf{62.88} & \textbf{45.31}\small{(+6.05)} & \textbf{51.95}\small{(+5.63)} \\
\bottomrule
\end{tabular}%
}
\end{table}

\subsection{Planning and Cold Start Analysis (RQ3)}
\label{sec:cold}

\begin{figure*}[t]
  \centering
\begin{subfigure}[t]{0.46\textwidth}
    \centering
    \includegraphics[width=\linewidth]{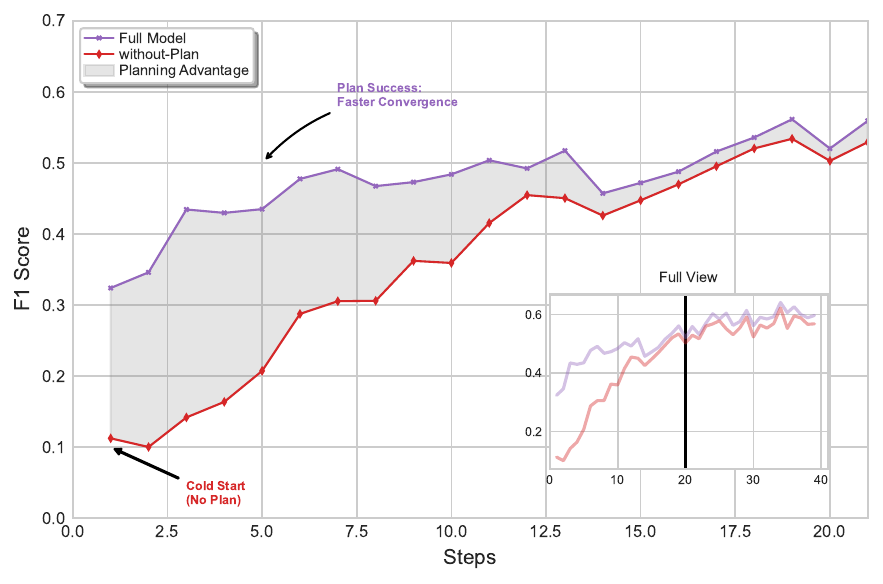}
    \caption{HotpotQA}
    \label{fig:f1_hot3}
   \end{subfigure}
  \begin{subfigure}[t]{0.46\textwidth}
    \centering
    \includegraphics[width=\linewidth]{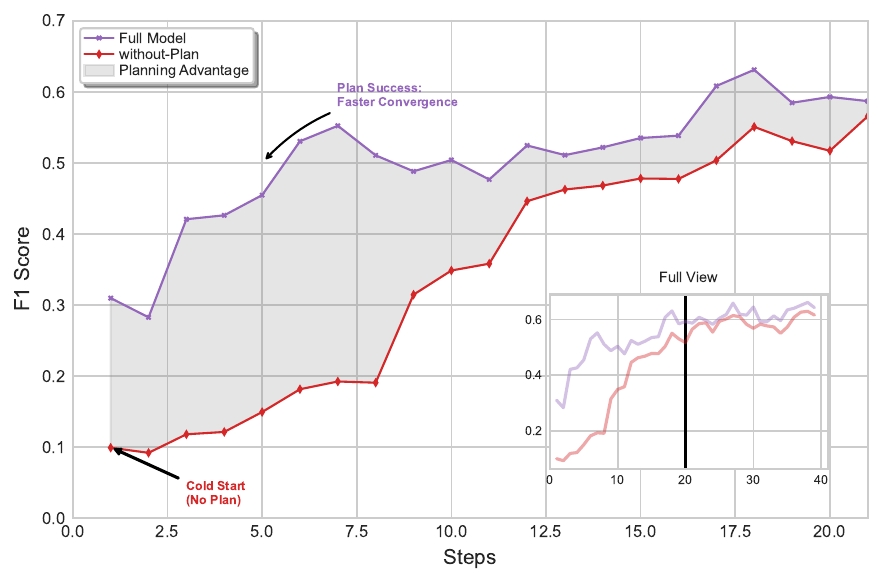}
    \caption{2Wiki}
    \label{fig:f1_wiki3}
  \end{subfigure}
  \begin{subfigure}[t]{0.46\textwidth}
    \centering
    \includegraphics[width=\linewidth]{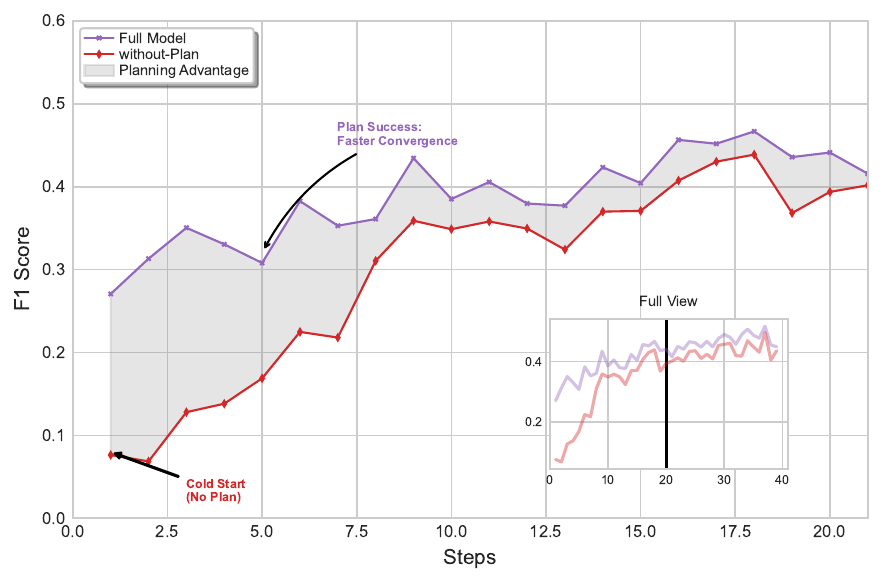}
    \caption{PopQA}
    \label{fig:f1_popq}
   \end{subfigure}
  \begin{subfigure}[t]{0.46\textwidth}
    \centering
    \includegraphics[width=\linewidth]{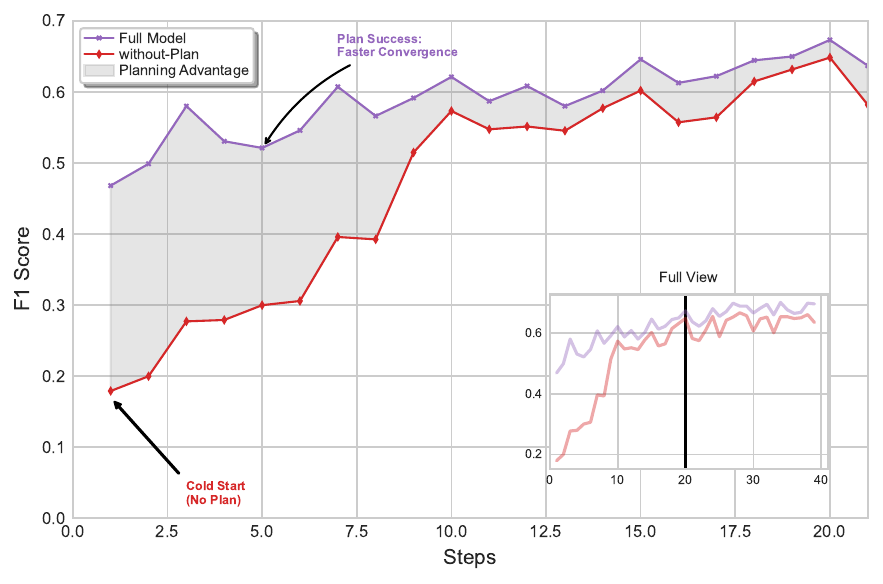}
    \caption{TriviaQA}
    \label{fig:f1_triv3}
  \end{subfigure}

  \caption{Impact of planning in terms of F1 on Qwen2.5-3B.
  }
  \label{fig:cold3}
\end{figure*}

To address RQ3, we compare PHyRR framework 
against its version without the planning component during learning. 
As shown in Figure \ref{fig:cold3}, 
the version without the plan shows a clear cold-start problem: F1 is low for early steps, 
while PHyRR starts much higher. 
e.g., on PopQA (Figure \ref{fig:f1_popq}), the PHyRR reaches ~0.30–0.35 F1 at steps 3–4, while its version without planning needs until steps 8–9. 
Planning helps small backbones more; e.g., averaged EM across datasets shows that removing the plan drops performance by 3.12\% for Qwen2.5-3B and 6.09\% for Qwen2.5-1.5B. So while Qwen2.5-3B has higher overall performance, Qwen2.5-1.5B performance relies more on planning.
We also checked whether generated queries during learning in PHyRR actually follow the plan or just ignore it, so we measure word overlap between each generated query and its best-matching plan. The results show that average alignment is 75\%, and 70\% for Qwen2.5-3B and Qwen2.5-1.5B, respectively. This confirms the plan actually acts as an anchor rather than being ignored after the first step. 

\section{Conclusion}
\label{sec:conclusion}
In this work, we studied why multi-hop reasoning is hard for LMs. We framed this question as a graph representation problem, where we assumed statements as nodes and valid reasoning steps as edges. We showed that while long chains can be represented, the confidence of the model that separates correct links from wrong ones shrinks as chains increase, making them easier to learn wrong.
This motivated PHyRR, which includes planning followed by an adaptive retrieval-reasoning process. PHyRR is optimized with RL, based on a theoretically grounded multi-component reward. The planning component creates a plan that breaks a query into short sub-goals and then performs hypergraph retrieval and reasoning adaptively based on the resulting plan.
Experimental results showed the superiority of PHyRR over baselines across four QA benchmarks.

\subsubsection*{Acknowledgments}
Computational resources were provided by the National Academic Infrastructure for Supercomputing in Sweden (NAISS), funded by the Swedish Research Council.

\bibliography{iclr2027_conference}
\bibliographystyle{iclr2027_conference}

\appendix

\newpage

\section{Canonical embedding and Low-Rank Decomposition}
\label{sec: how_well}
In this part, we elaborate on the discussion in section \ref{sec: LM_Graph} by showing that canonical embeddings are tightly connected to the SVD of suitably weighted adjacency matrices.
To begin with, consider an arbitrary embedding $(\rmk,\ \rmq)$ of a graph $\calG$ with dimension $m$ and define its \emph{associated weight matrix} $A=(\braket{\mathrm{q}(u),\mathrm{k}(v)})_{u,v}$. Scale $A$ such that $\|A\|^2_{\mathrm{F}}=N$. This makes $A$ comparable to the unweighted adjacency matrix of $\calG$. Note that by construction, $A$ has a rank of at most $m$. Then, take $A=U\Sigma V^T$ as its truncated SVD with only $m$ largest singular values kept (the rest are zero). This means that $U,V$ are $n\times m$. Now, we may take the rows of $\sqrt{n}U$ and $\sqrt{n} V\Sigma$ as another set of keys and queries associated with the scaled weights $A$ and verify that they satisfy the relations in \eqref{eq:canonical}, because $U^TU=V^TV=I$ and $Tr(\Sigma^2)=\|A\|^2_{\mathrm{F}}=N$. This construction shows that 
requiring a canonical embedding is not more restrictive than requiring an arbitrary embedding, as they are associated with the same scaled weights $A$. Specifically, every $m-$dimensional canonical embedding with a given margin $\epsilon$ is obtained by the truncated SVD of a suitable map $A$ given by the following:
\begin{defi}
    We say that a map $A = V\times V\to \bbR$ is $m-${\bf compatible} with the graph $\calG$ if $A$ has rank at most $m$ (as a square matrix), $\|A\|^2_\mathrm{F}=N$, and $A(u,v)>0$ for every edge and $A(u,v)\leq 0$ for nonedges. We refer to the smallest value of $A(u,v)$ for the edges as the {\bf margin} of $A$. 
\end{defi}

In the next definition, we also consider a more general case with a non-trivial truncation step, which is more likely to appear in practice:

\begin{defi}
    For a map $A = V\times V\to \bbR$ with SVD $A=U\Sigma V^T$ (as a square matrix), we refer to $A'_m=U\Sigma'_m V^T$ as the $m-${\bf spectral truncation} of $A$, where $\Sigma'_m$ retains the $m$ largest diagonals of $\Sigma$ and sets the rest to zero. Then, we say that $A$ is $m-${\bf adaptable} to the graph $\calG$ if $\|A\|^2_\mathrm{F}=N$ and $A'_m(u,v)>0$ for every edge and $A'_m(u,v)\leq 0$ for nonedges. We refer to the smallest value of $A'_m(u,v)$ for the edges as the {\bf margin} of $A$. 
\end{defi}
Note that in this extended definition, the $m-$spectral truncation $A'_m$ becomes an $m-$compatible map only after a suitable scaling. 


\subsection{Statistical Hardness of Learning Embeddings}

Language models are trained by noisy observations of the inference graph $\calG$. In this section, we establish that despite the large size of $\calG$, the existence of a low-rank embedding as predicted by Theorem \ref{thm: existence} allows us to learn a fairly accurate estimate of it. However, we show that the noise imposes a shrinkage and perturbation effect on the embedding $(\rmk,\rmq)$ which can cause edges corresponding to a small margin flip. This precisely means that we might get $\braket{\rmk(u),\rmq(v)}>0$ for a non edge  (hallucination) or $\braket{\rmk(u),\rmq(v)}\leq 0$ for an edge (missing). We model the observation process as a random map $ \hat A: V\times V\to\bbR$ assigning to every pair of nodes a real number, which indicates not only the observed edges or non-edges, but also the unobserved pairs. Our analysis is based on the following assumption:
\begin{assum}\label{assum:observation}
    Each observation $\hat A(u,v)$ is an independent 
    random variable  
    with the third absolute moment bounded by a universal constant $c$. Moreover, 
    with $\bbE[\hat A(u,v)]=\frac{1}{\sqrt{N}} A(u,v)$ and $\var[\hat A(u,v)]=\frac{\sigma^2}n$, where $\sigma$ is a positive constants and $A(u,v)$ is an $m-$adaptable weight to $\calG$ with $N$ edges and $n=o(N)$ nodes. Denoting the $i^\tth$ largest singular value of $A$ by $\sigma_i$, we have $\frac{\sigma_i}{\sqrt{N}}\to \bar\sigma_i$ for $i\geq m$ with distinct constants $\bar\sigma_i$.
\end{assum}
For an illustration of this assumption, see Appendix \ref{sec:example_svd}. While LMs are trained by complex algorithms, we consider a simpler learning scheme by truncating the SVD of $\hat A$ (regarded as a matrix). The following result characterizes this method, which can be obtained by slight simplification of the results in \cite{benaych2012singular}. Hence, the proof is omitted.   

\begin{theorem}\label{thm: svd_shrinkage}
    Suppose that Assumption  \ref{assum:observation} is satisfied. Take $\Omega=\left(U\in\bbR^{n\times m},\{\sigma_i\}_{i\in [m]},\ V\in\bbR^{n\times m}\right)$ as the SVD of $\hat A$, truncated to the $m$ largest singular values. 
    Supposed that $\sigma<\bar\sigma_i$. 
    Define $\hat\Omega=\left(\hat U\in\bbR^{n\times m},\{\hat\sigma_i\}_{i\in [m]},\ \hat V\in\bbR^{n\times m}\right)$ as follows:
    \begin{eqnarray}\label{eq:asymp_svd}
        &\hat U_i=\kappa_i U_i+\frac {\sigma}{\bar\sigma_i\sqrt{n}}G_i,
        \quad
        \hat V_i=\kappa_i V_i+\frac {\sigma}{\bar\sigma_i\sqrt{n}}H_i,
        \nwl
        &\hat\sigma_i=\bar\sigma_i+\frac{\sigma^2}{\bar\sigma_i},\quad \kappa_i^2=1-\frac {\sigma^2}{\bar\sigma^2_i}
    \end{eqnarray}
    where the subscript $i$ denotes
    the $i^\tth$ column of a matrix and $G_i,H_i$ are independent standard Gaussian random vectors.
    Then, for every 1-Lipschitz real function $\Phi(\Omega)$ (under Frobenius norm of matrices and supremum norm of arguments) we have 
    %
     $\left|\bbE[\Phi(\hat \Omega)]-\bbE[\Phi(\hat \Omega)]\right|\leq \frac {c'}{\sqrt{n}}$   
    for a universal constant $c'$.
\end{theorem}
Theorem \ref{thm: svd_shrinkage} characterizes the perturbation of the finitely truncated SVDs, caused by random observations.
It shows that, for a sufficiently large number of observations, the singular vectors are corrupted by shrinkage factors $\kappa_i$ and 
noise, and the singular values shift due to the observation noise. 

\subsection{Example of Graph Embedding by SVD}
\label{sec:example_svd}
In this part, we elaborate on the example introduced in section \ref{sec: LM_Graph}. In this example, we assume that $n=o(N)$ and observe each pair $(u,v)$ with an equal probability $p=\frac{n}{4N\sigma^2}$,  and respectively set $\hat A(u,v)=p+1,p-1$ whenever an edge or a non-edge (negative sampling) is observed and set $\hat A(u,v)=p$ when the pair remains unobserved. Note that for simplicity, there is no noise in observation. It is simple to check that we may write $\hat A(u,v)=\frac{n}{2\sigma^2\sqrt{N}}\left(\frac 1{\sqrt{N}}A+\frac{\sigma}{\sqrt{n}} G\right)$, where $A$ is the adjacency matrix, $G$ is a matrix of independent, centered bounded binary random variables with unit variance. Now, we can express the exact result mentioned in Theorem \ref{thm:summary}. Suppose that we take the SVD of $\hat A$ truncated to the largest $m$ singular values. Then, we may invoke Theorem \ref{thm: svd_shrinkage} according to which the singular vectors and values of $\hat A$ are given by $\hat U,\hat V$ and $\frac{n}{2\sigma^2\sqrt{N}}\hat\sigma_i$ in \eqref{eq:asymp_svd}, respectively. Then, the predicted score $\braket{\rmk(u),\rmq(v)}$ for an edge is given by the random variable
\begin{eqnarray}
    T(u,v)=\suml_{i=1}^m\left(\kappa_i U_i(u)+\frac {\sigma}{\bar\sigma_i\sqrt{n}}G_i(u)\right)
        \left(\kappa_i V_i(v)+\frac {\sigma}{\bar\sigma_i\sqrt{n}}H_i(v)\right)\left(\bar\sigma_i+\frac{\sigma^2}{\bar\sigma_i}\right).
\end{eqnarray}
This leads to the following corollary, which is the exact statement of Theorem \ref{thm:summary} in the main body of the paper:
\newtheorem{cort}{Corollary}
\begin{cort}\label{cor:summary}
The probability of missing an edge $(u,v)$ is given by $\Pr(T(u,v)\leq 0)$ and the probability of hallucinating a nonedge $(u,v)$ is given by $\Pr(T(u,v)>0)$. These parameters solely depend on the true embedding $(U_i(u),V_i(v))$ and singular values $(\bar\sigma_i)$ as well as $\rho,\sigma$. In addition, suppose that $\maxl_{i,u}|U_i(u)|=O(\frac 1{\sqrt{n}})$ and $\maxl_{i,u}|V_i(u)|=O(\frac 1{\sqrt{n}})$. Then, the first order expansion of $T(u,v)$ is give by
\begin{eqnarray}
    T(u,v)=\suml_{i=1}^mU_i(u)V_i(v)\bar\sigma_i+\frac{\sigma}{n}\Gamma(u,v)+ O(\sigma^2),
\end{eqnarray}
where $\Gamma(u,v):=\sqrt{n}\left(\suml_{i=1}^m\frac{U_i(u)H_i(v)}{\bar\sigma_i}+\suml_{i=1}^m\frac{U_i(u)H_i(v)}{\bar\sigma_i}\right)$ is a centered Gaussian random variable with finite variance. In particular, for a critical edge, we have $\suml_{i=1}^mU_i(u)V_i(v)\bar\sigma_i=\frac{\epsilon}{\sqrt{N}}$ and hence for small $\sigma$, the probability of missing a critical edge is given by $$\Pr\left(\frac{\epsilon}{\sqrt{N}}+\frac{\sigma}{n}\Gamma(u,v)\leq 0\right)=\Pr\left(\epsilon+\sigma\sqrt{\rho}\Gamma(u,v)\leq 0\right),$$ depending on $\epsilon, \sigma,\rho$.
\end{cort}

\begin{figure}[t]
  \centering
  \includegraphics[width=0.85\linewidth]{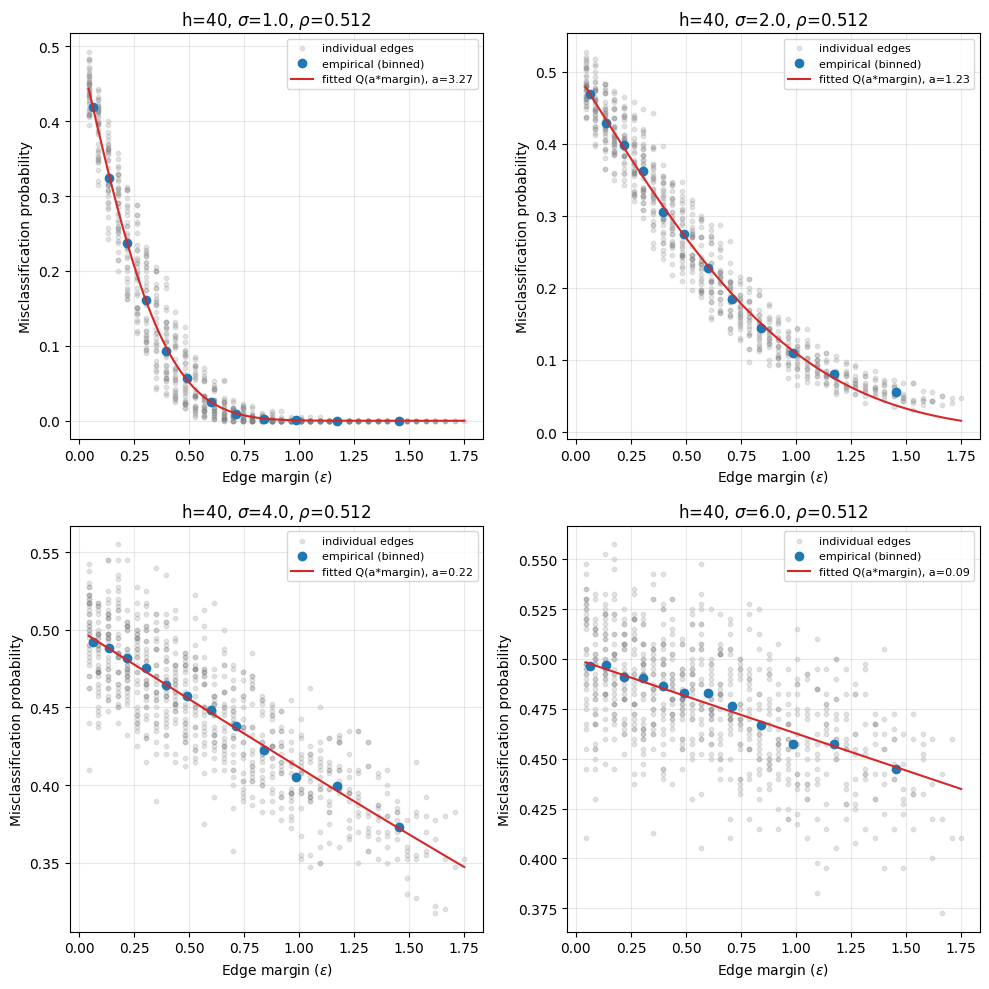}
  \caption{Misclassification probability vs 
  margin across different noise $\sigma=1,2,4,6$.}
  \label{fig:thm1-flip}
\end{figure}


\section{Proof of Theorem \ref{thm: existence}}
\label{sec:th1_proof}
        Let us first prove the result for a chain (total ordering), where $w=1$, $h=n$, and $N\asymp n^2$. First, we index the elements by $i=1,2,\ldots, n$ in an ascending order (i.e. $u_i\to u_j$ for $i\leq j$). Take $A=(a_{ij})$ where $a_{ij}=C(i-j+1)$ with a suitable normalization factor $C$ to make $\|A\|_\mathrm{F}^2=N$. Then, we observe that $A$ is a 2-compatible map, which proves part 1. For part b define $Q=(q_{ij})$, where
        \begin{eqnarray}
            q_{ij}=\left\{\begin{array}{cc}
                -\sqrt{\frac{n-j+1}{n(j-1)}} & i<j \\
                  \sqrt{\frac{j-1}{n(n-j+1)}} & i\geq j>1\\
                  \frac 1{\sqrt{n}} & j=1
            \end{array}\right.
        \end{eqnarray}
        One can verify by direct calculations that $Q$ is an orthonormal matrix. Assume an $m-$compatible weight matrix $A$ with margin $\epsilon$. Since the sign pattern of $A$ and $Q$ are identical, we have
        \begin{eqnarray}
            &\tr(Q^TA)=\suml_{i, j}q_{ij}a_{ij} \geq \epsilon \suml_{i\geq j}q_{ij}=\epsilon\sqrt{n}+ \epsilon\suml_{j>1} (n-j+1)\sqrt{\frac{j-1}{n(n-j+1)}}=\nwl
            &\epsilon\sqrt{n}+n^{\frac 32}\epsilon\suml_j\frac 1n\sqrt{\left(\frac{j-1}{n}\right)\left(\frac{n-j+1}{n}\right)},
        \end{eqnarray}
        where the last term is a Riemannian sum and converges to 
        $\int_0^1 \sqrt{x(1-x)}\,dx = \frac{\pi}{8}$. We conclude that there exists a universal constant $c$ such that $\tr(Q^TA)\geq cn^{\frac 32}\epsilon$ (in fact, $c=\frac{\pi-1} 8$ works). Now, we apply the arithmetic mean -quadratic mean (AM-QM) inequality to the singular values of $A$ and note that there are only $m$ nonzero singular values, which leads to $\sqrt{m}\|A\|_\mathrm{F}\geq \|A\|_*$, where $\|A\|_*$ denotes the trace norm (Schatten 1-norm)  of $A$. Moreover, we have
        \begin{eqnarray}
            \|A\|_*=\maxl_{P\in \mathbf{O}(n)}\tr(P^TA)\geq \tr(Q^TA)\geq cn^{\frac 32}\epsilon,
        \end{eqnarray}
        where $\mathbf{O}(n)$ denotes the $n-$dimension orthogonal group. Noting that $\|A\|_\mathrm{F}=n$, we conclude that $n\sqrt{m}\geq cn^{\frac 3 2}\epsilon$, which gives the result.
        
        Now, we consider a general poset. Take $C_1, C_2,\ldots, C_w$ as disjoint chains covering the poset. Take $e_1,e_2,\ldots, e_w$ as an orthonormal basis of $\bbR^w$. We already proved above that there exists a 2-dimensional embedding $\rmk^{(k)}(u), \rmq^{(k)}(u)$ on $C_k$. We set $\rmk^{(k)}(u)=\rmq^{(k)}(u)=0$ if $u$ does not belong to $C_k$ and define
        \begin{eqnarray}
            \rmk(u):=\suml_k\rmk^{(k)}(u)\otimes e_k,\quad \rmq(u):=\suml_k\rmq^{(k)}(u)\otimes e_k,
        \end{eqnarray}
        where $\otimes$ denotes the outer product. Note that $\rmk,\rmq$ ar $2w-$dimensional and  
        \begin{eqnarray}
            \braket{\rmq(u),\rmk(v)}=\suml_k\braket{\rmq^{(k)}(u),\rmk^{(k)}(v)}
        \end{eqnarray}
        Since the chains partition the poset, only one of the summands can be nonzero when $u,v$ belong to the same chain. As a result, $\braket{\rmq(u),\rmk(v)}>0$ if and only if $u\to v$. This proves part 1. For part 2, take a canonical embedding of the poset with margin $\epsilon$ and the corresponding compatible weights $A$. Take $A'$ as the restriction of $A$ to a block corresponding to the longest chain $k$ and note that $A'\times \frac{N}{N_k}$  is a compatible weight with margin $\epsilon \frac{N}{N_k}\geq\epsilon$, where $N_k$ is the number of edges in the longest chain. Applying the bound derived for the single chain completes the proof\footnote{One can refine this bound by repeating the argument for a single chain with blocks of $Q$ matrices for each chain and conclude that $\epsilon\leq c\nicefrac{\sqrt{m\suml_k h_k^2}}{\left(\suml_k h_k^{\frac 32}\right)}$, where $h_k$ is the length of each chain. This, for example, shows that the margin is even smaller if there are many long chains. We omit this result as it is beyond our goal.}.

\begin{figure*}[t]
  \centering
  \begin{subfigure}[t]{0.47\textwidth}
    \centering
    \includegraphics[width=\linewidth]{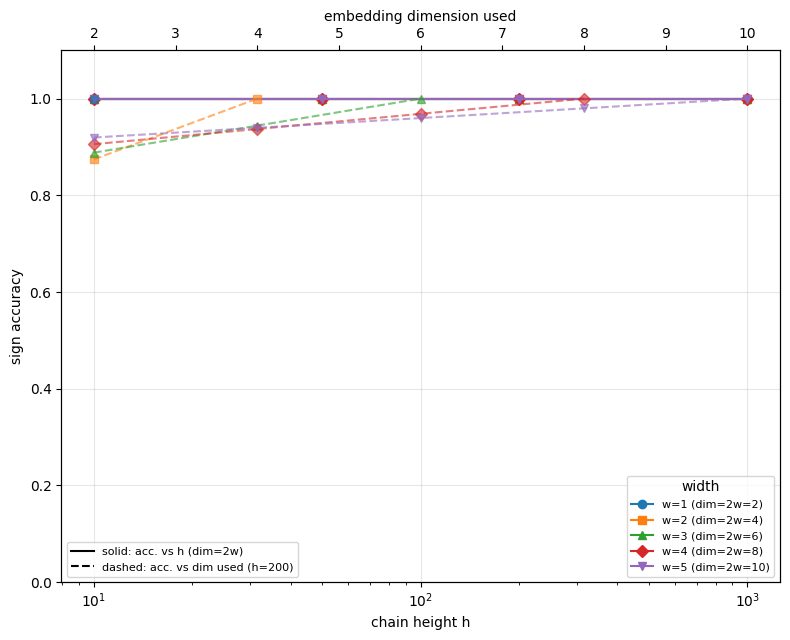}
    \caption{
    Accuracy vs. chain and embedding dimension}
    \label{fig:therom2-1-dim_necessity}
  \end{subfigure}
  \hfill
  \begin{subfigure}[t]{0.49\textwidth}
    \centering
    \includegraphics[width=\linewidth]{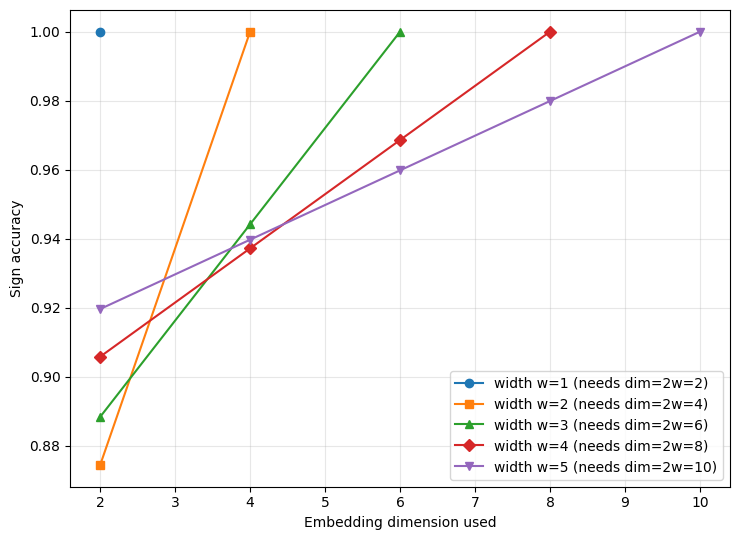}
    \caption{zoomed of accuracy vs. embedding dimension}
    \label{fig:therom2-1-dim_combined}
  \end{subfigure}

  \caption{{Embedding dimension depends on width $w$, not on height $h$.} \textbf{(a)} The solid curves (bottom axis) show accuracy
  is 1.0 for any chain height $h$.
  The dashed curves (top axis) show accuracy as the number
  of used embedding dimensions that is below $2w$.
  \textbf{(b)} A zoomed view of the dashed curves.}
  \label{fig:therom2-1}
\end{figure*}

\begin{figure*}[t]
  \centering
  \begin{subfigure}[t]{0.48\textwidth}
    \centering
    \includegraphics[width=\linewidth]{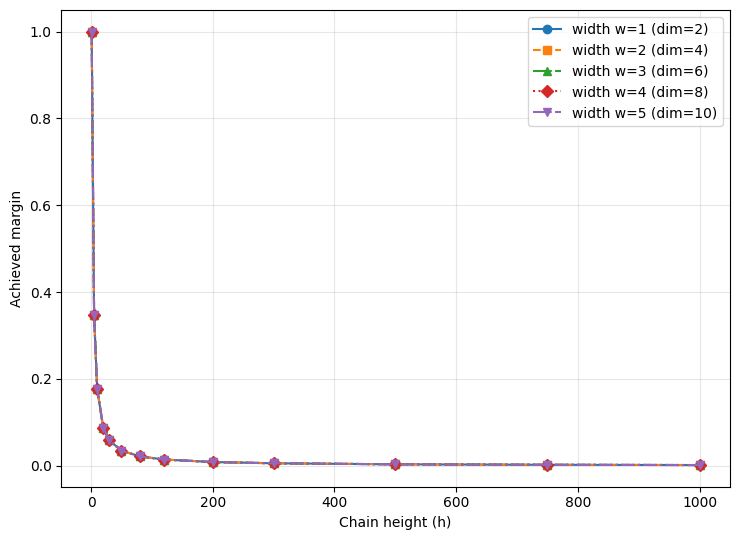}
    \caption{Linear scale}
    \label{fig:therom2-2-linear}
  \end{subfigure}
  \hfill
  \begin{subfigure}[t]{0.48\textwidth}
    \centering
    \includegraphics[width=\linewidth]{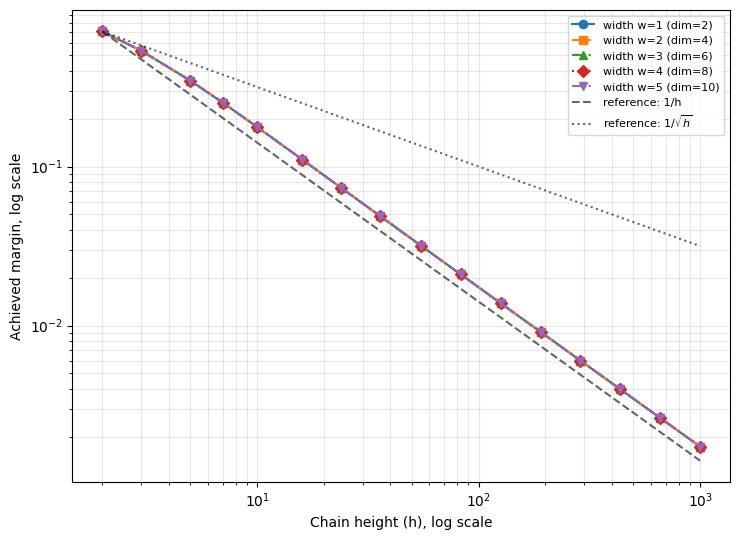}
    \caption{Log-log scale, with reference slopes}
    \label{fig:therom2-2-log}
  \end{subfigure}

  \caption{  {
  Margin shrinks as chain height $h$ grows, independent
  of width $w$.} 
  }
  \label{fig:therom2-2}
\end{figure*}

\subsection{Testing the Height Prediction of Theorem \ref{thm: existence} in LLMs}
\label{app:llm_analysis}
To connect our theoretical analysis with the behavior of actual LLMs, we compare PHyRR with its variant without planning on the 2WikiMultiHopQA dataset. 
Theorem \ref{thm: existence} predicts that the margin of critical links shrinks with the height of the inference chain, i.e., the number of steps that must be performed in sequence. We therefore group questions by height. 
Table~\ref{tab:height} reports the gain from planning in EM and F1 for each height. Planning improves both metrics on height-2 questions for both model sizes, while it brings no benefit on height-1 questions. This pattern is consistent with our analysis, which means decomposition helps when there is a sequential chain to break, whereas comparison questions consist of parallel lookups with no chain to shorten, so the plan only adds steps. 
 
\begin{table}[h]
\centering
\small
\caption{Gain from planning by chain height on 2Wiki dataset.}
\label{tab:height}
\begin{tabular}{llr rr}
\toprule
 & & & \multicolumn{2}{c}{Gain from planning (pp)} \\
\cmidrule(lr){4-5}
Model & Height & Share of questions & EM & F1 \\
\midrule
\multirow{4}{*}{3B}
 & 1   & 25\%  & $-0.8$ & $-0.8$ \\
 & 2   & 75\%  & $+3.9$ & $+1.8$ \\
 & All & 100\% & $+3.1$ & $+1.1$ \\
\midrule
\multirow{4}{*}{1.5B}
 & 1   & 25\%  & $-3.1$ & $-3.4$ \\
 & 2   & 75\%  & $+6.3$ & $+3.9$ \\
 & All & 100\% & $+3.1$ & $+0.5$ \\
\bottomrule
\end{tabular}
\end{table}
 
To distinguish failures of retrieval from failures of reasoning, we consider all questions whose answer is not yes/no and check whether the gold answer appears in the knowledge retrieved during the trajectory (Table~\ref{tab:reasoning_errors}). Among questions where the gold answer was retrieved, planning reduces the rate of wrong final answers for both models, while the answer is also retrieved slightly more often. Thus, planning improves how the model uses the retrieved knowledge, not only what it retrieves.

\begin{table}[h]
\centering
\small
\caption{Answer retrieval and reasoning errors on 2Wiki dataset. A reasoning error means the gold answer was retrieved, but the final answer is wrong. Higher is better for retrieval ($\uparrow$), lower is better for errors ($\downarrow$).}
\label{tab:reasoning_errors}
\begin{tabular}{l rrr rrr}
\toprule
 & \multicolumn{3}{c}{Answer retrieved (\%) $\uparrow$} & \multicolumn{3}{c}{Reasoning error (\%) $\downarrow$} \\
\cmidrule(lr){2-4} \cmidrule(lr){5-7}
Model & w/o plan & w/ plan & Change & w/o plan & w/ plan & Change \\
\midrule
3B   & 70.8 & 72.6 & \textbf{+1.8} & 38.7 & 37.7 & \textbf{$-$1.0} \\
1.5B & 68.9 & 72.6 & \textbf{+3.7} & 58.9 & 54.5 & \textbf{$-$4.4} \\
\bottomrule
\end{tabular}
\end{table}

\section{Knowledge Hypergraph Representation}
\label{sec:alg_hyper}
\begin{figure}
	\centering
\includegraphics[width=0.9\textwidth]{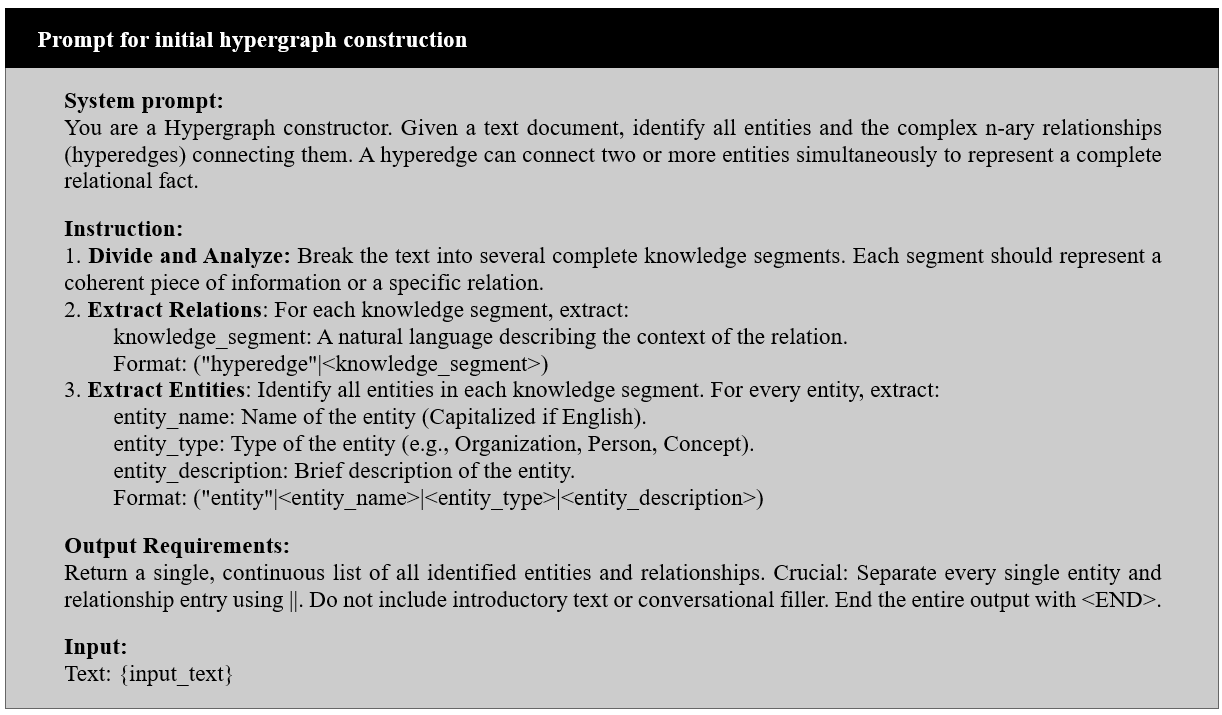}
	\caption{Prompt $\mathcal{P}_{\mathrm{Hyper}}$ for initial hypergraph construction (Step A).}
	\label{promt_int}
\end{figure}

We detail here how the knowledge hypergraph $\mathcal{GH}$ is constructed to use during the retrieval process. For a given corpus $\mathcal{K}$, we construct $\mathcal{GH}$ in two steps:

\textit{(A) Initial hypergraph construction:}
\label{sec:stepa}
First, we use an LLM with a prompt $\mathcal{P}_{\mathrm{Hyper}}$ (Shown in Figure \ref{promt_int}) to extract $n$-ary relational facts through an automated pipeline \cite{luo2025hypergraphrag}. 
For each document $d \in \mathcal{K}$, extract a sequence of hyperedges $e_i$ for $i=1,\ldots, n(d)$, with the corresponding set of participating entities $s_e$, where $n(d)$ denotes the number of facts extracted from the document $d$. Then, we construct $\mathcal{GH}^0$ by aggregating all extracted hyperedges and their entities across the corpus, i.e., $E^0 = \bigcup_{d \in \mathcal{K}}  \bigcup_{i=1}^{n(d)} \{e_i\}$  and $V^0 = \bigcup_{d \in K}  \bigcup_{i=1}^{n(d)} \{s_{e_i}\}$. 

\begin{figure*}
	\centering
\includegraphics[width=0.9\textwidth]{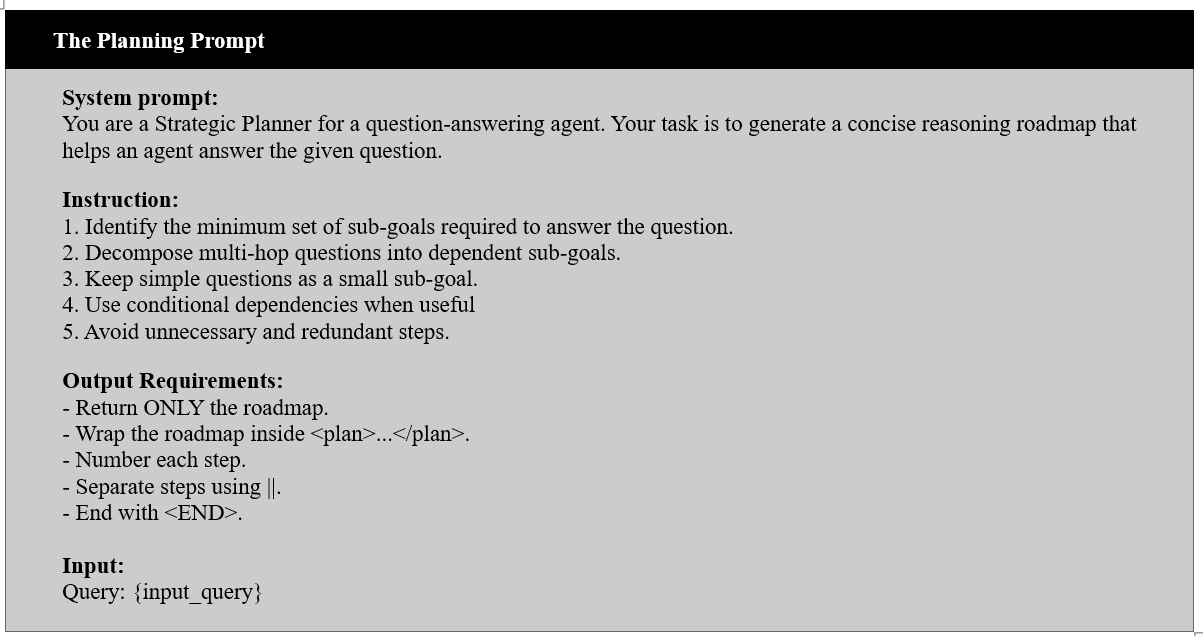}
	\caption{Prompt $\mathcal{P}_{\mathrm{Plan}}$ for creating plan.}
	\label{promt_planner}
\end{figure*}

\begin{figure*}
	\centering
\includegraphics[width=0.9\textwidth]{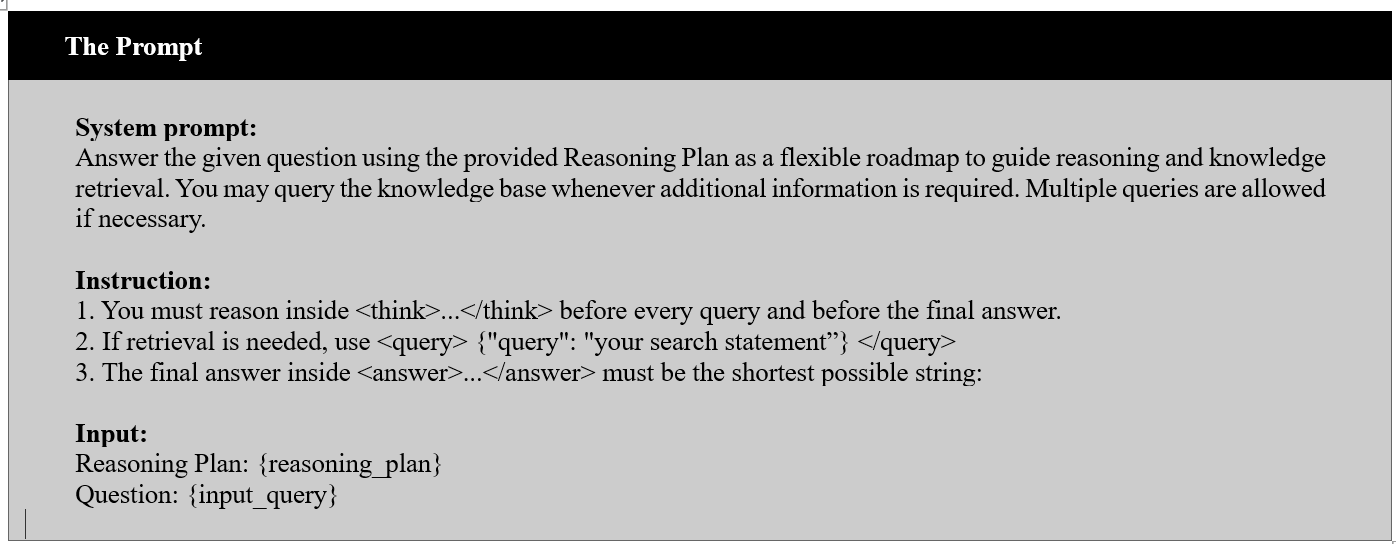}
	\caption{Prompt $\mathcal{P}_{\mathrm{AgenticQA}}$ }
	\label{promt_proposed}
\end{figure*}
\textit{(B) Synonym and overlapping detection:}
\label{stepb}
Despite the capability of hypergraphs 
, they are prone to the ambiguity imposed by synonyms or overlaps among hyperedges \cite {li2024hypergraph}. 
To alleviate this problem, we refine $\mathcal{GH}^0$ with synonym and overlapping detection.
For synonyms, we calculate a contextual embedding $v_i^{\mathrm{ctx}}$  for each entity $v_i\in V^0$, 
as follows:
\begin{equation}
v_i^{\mathrm{ctx}}=\phi(v_i)+\frac{1}{\mid\mathrm{Hyper}_i\mid}\sum_{e\in\mathrm{Hyper}_i}{\phi(e)},
\label{eq:context_vector}
\end{equation}
where the set $\mathrm{Hyper}_i:=\{e\mid e\in E,v_i\in s_e\}$, including all hyperedges $e$ with $v_i$ in its set of entities $s_e$. $\phi(\cdot)$ is a text encoder that maps an input (an entity or a relation) into a dense embedding.
Subsequently, we look for entities 
with the same concept, based on the similarity score: 
\begin{eqnarray}
\mathrm{sim}_{\mathrm{multi}}(v_i,v_j)=\alpha\cdot\cos(\phi(v_i),\phi(v_j))+(1-\alpha)\cdot\cos(v_i^\mathrm{ctx},v_j^\mathrm{ctx}),
\label{eq:sim_multi}
\end{eqnarray}
where $\alpha\in[0,1]$ is a weighting parameter. An entity pair $(v_i,v_j)$ is considered a candidate for synonym merging if $\mathrm{sim}_{\mathrm{multi}}(v_i,v_j)$ bigger than a threshold. 
Each candidate pair is then checked by 
LLM, which decides whether the two entities refer to the same real-world concept. We keep only the confirmed pairs and build a similarity graph over them where entities connected directly or through a chain of confirmed pairs form a new synonym hyperedge $e_{\mathrm{syn}}$ added to $E_{\mathrm{syn}}$.
For overlaps, we identify hyperedge pairs
$e_i=(s_i,\ell_i)\in E^0$ and $e_j=\left(s_j,\ell_j\right)\in E^0$ that share entities 
$ s_i \cap s_j \neq \emptyset$ and their relation descriptions are semantically similar based on similarity $\operatorname{cos}(\ell_i, \ell_j)$.

Then we use an LLM to confirm that these hyperedges are truly redundant.
Confirmed pairs are merged into $e_\mathrm{overlap}=\left(s_i\cup s_j,\ell_\mathrm{overlap}\right)$ added to $E_{\mathrm{overlap}}$, where 
$\ell_{\mathrm{overlap}}$ concatenates the two original relation descriptions. Finally, we update the initial hypergraph as $\mathcal{GH}=(V^0,E^+)$ where $E^+=E^0\cup{E_{\mathrm{overlap}}}\cup{E_{\mathrm{syn}}}$.

\section{Prompt Used in PHyRR}
\label{propmt}
We use prompts for some parts, including knowledge hypergraph construction (Section \ref{sec:stepa}), planning, and the main agentic QA. The planning component uses 
$\mathcal{P}_{\mathrm{Planner}}$ prompt, shown in Figure \ref{promt_planner}, to generate an initial plan, and the agentic QA uses 
 $\mathcal{P}_{\mathrm{AgenticQA}}$ prompt as shown in Figure  \ref{promt_proposed}.

\section{Experimental Settings}

\textbf{Datasets:}
We evaluate PHyRR framework on four QA benchmarks, including multi-hop benchmarks HotpotQA \cite{Hotpotqa} and 2WikiMultiHopQA \cite{ho2020_2wikimultihopqa}, and single-hop PopQA \cite{mallen2023popqa} and TriviaQA \cite{joshi2017triviaqa}, based on the FlashRAG toolkit.
These datasets cover diverse reasoning complexity, evidence distribution, and single-hop and multi-hop reasoning tasks.  

\textbf{Evaluation Metrics:}We used Exact Match (EM) and F1 as measures for evaluation of PHyRR, which are widely used in this domain.
EM evaluates whether the predicted answers match exactly with the gold answers or not, while F1 evaluates the overlap between them.

\textbf{Baselines:}
We compare PHyRR with six baselines, as shown in Table \ref{tab:baseline}, covering both prompt-based and RL-based methods with different retrieval strategies, including no/text/graph retrieval. The baselines are: 
{1. IO (LLM-only)}: LLM directly generates answers using only its internal knowledge, without using
any extra reasoning steps or external knowledge. 
{2. StandardRAG}\cite{lewis2020rag}: LLM first uses external knowledge to find relevant information and then generates answers based on it. {3. HyperGraphRAG}\cite{luo2025hypergraphrag}: LLM retrieves information from external knowledge represented as a hypergraph before generating answers. {4. R1}\cite{guo2025deepseekr1}: An RL approach that improves LLM's reasoning to generate answers without any retrieval. 
{5. Search-R1}\cite{jin2025searchr1trainingllmsreason}: An RL approach that trains LLMs to automatically retrieve relevant information from external knowledge to improve reasoning, and finally {6. Graph-R1}\cite{luo2025graphr1}: An RL approach to improve interaction between external knowledge based on graph and reasoning.

\begin{table}[t]
\centering
\small
\caption{Baseline methods.}
\begin{tabular}{l l l l l l l}
\hline
\textbf{Category} & \textbf{Method} & \textbf{Retrieval} & \textbf{Algorithm} \\
\hline
Prompt-based & IO (LLM-only) &  -- & -- \\
 & StandardRAG  & Text  & -- \\
 & HyperGraphRAG  & Graph & -- \\
\hline
RL-based & R1  & -- & GRPO \\
 & Search-R1  & Text  & GRPO \\
 & Graph-R1 & Graph  & GRPO \\
\hline
\end{tabular}

\label{tab:baseline}
\end{table}

\textbf{Implementation Details:}
We use Qwen-2.5-3B-Instruct and Qwen-2.5-1.5B-Instruct \cite{qwen2.5} as the backbone LLM. We use the FlagEmbedding framework with top-5 relevance for retrieval and the embedding model bge-large-en-v1.5 for embedding\cite{bge-m3}. 
\end{document}